\newif\ifpublicpreprint
\publicpreprintfalse

\ifpublicpreprint
  \PassOptionsToClass{preprint}{elsarticle}
\else
  \PassOptionsToClass{review}{elsarticle}
\fi
\documentclass[letterpaper,11pt,onecolumn,number,nopreprintline]{elsarticle}
\usepackage[hmargin=0.75in,vmargin=0.75in]{geometry}
\usepackage[T1]{fontenc}
\usepackage{lmodern}
\usepackage{amsmath,booktabs,graphicx,xcolor}
\usepackage{amssymb}
\usepackage[ruled,linesnumbered,vlined]{algorithm2e}
\SetKwInOut{Input}{Input}
\SetKwInOut{Output}{Output}
\usepackage{array}
\usepackage[font=small,labelfont=bf]{caption}
\usepackage[font=small]{subfig}
\usepackage{textcomp}
\usepackage{url}
\usepackage{verbatim}
\usepackage{tabularx}
\usepackage[normalem]{ulem}
\usepackage{multirow}
\usepackage{makecell}
\usepackage{microtype}
\usepackage{enumitem}
\setlist{itemsep=2pt,parsep=0pt,topsep=4pt}
\usepackage[hidelinks]{hyperref}
\allowdisplaybreaks[2]
\journal{Omega}

\newcommand{\aidisclosure}{During the preparation of this work the authors used OpenAI's ChatGPT Astra 6.2 to edit text and to help find relevant papers in related areas. After using this tool, the authors reviewed and edited the content as needed and take full responsibility for the content of the publication.}

\newtheorem{proposition}{Proposition}[section]
\newproof{proof}{Proof}

\begin{document}
\begin{frontmatter}

\title{HeatFlow: A Non-Autoregressive Solution to the Cloud Workflow Scheduling Problem}
\author[illinois]{Vivek Anand Rajopanth\corref{corresponding}}
\ead{var4@illinois.edu}
\author[illinois,sutd]{Rakesh Nagi}
\author[ibm]{Asser Tantawi}
\cortext[corresponding]{Corresponding author.}
\ifpublicpreprint\nonumnote{Author preprint.}\fi
\address[illinois]{University of Illinois Urbana-Champaign, Urbana, IL 61801, United States}
\address[sutd]{Singapore University of Technology and Design, Singapore 487372}
\address[ibm]{IBM Thomas J. Watson Research Center, Yorktown Heights, NY, United States}

\begin{abstract}
\ifpublicpreprint\else\linespread{1.5}\selectfont\fi
Efficiently orchestrating large batches of data and compute-intensive workflows is a central challenge for modern cloud platforms. Existing production schedulers rely on hand-crafted heuristics that trade solution quality for speed, whereas exact approaches such as Mixed Integer Linear Programming (MILP) can deliver optimal schedules that are prohibitively slow for use in practice. We introduce HeatFlow, an MILP-aided, non-autoregressive Graph Neural Network (GNN) framework with low scheduling latency for the cloud workflow scheduling problem. HeatFlow consists of GNNs that predict an ordering of operations along with an allocation of operations to resources. The resulting “heat maps’’ are decoded using a lightweight heuristic that guarantees feasibility. Training labels are harvested offline from an MILP that accounts for all relevant constraints in the cloud environment. Experiments on the TPCH and Alibaba traces demonstrate that HeatFlow attains gaps of 5.44\% and 2.91\% respectively compared to the best known incumbent, and around a 53\% improvement over the best heuristic baseline on the synthetic SRASearch dataset. Furthermore, experiments conducted on a simulated Kubernetes KWOK cluster validate HeatFlow’s robustness---outperforming heuristic baselines on average by around 8-11\% even in the presence of pod lifecycle uncertainties, highlighting the promise of learning-augmented optimization for cloud schedulers and for other similar combinatorial problems.
\ifpublicpreprint
  \par\smallskip\noindent\textbf{AI disclosure.} \aidisclosure
\fi
\end{abstract}

\end{frontmatter}
\thispagestyle{plain}

\section{Introduction}\label{sec:introduction}

The last decade has witnessed an unprecedented surge in data and compute‑intensive workflows driven by large‑scale machine‑learning (ML) training, continuous integration/con\-tinuous deployment (CI/CD) pipelines, and the growing adoption of AI‑powered agentic systems~\cite{gridach_agentic_2025}. Cloud providers invest large amounts of money every year to operate massive compute clusters; a small improvement in resource utilization can translate into millions in annual savings along with sizable reductions in energy consumption~\cite{wfsched-survey-buyya}. Efficiently scheduling these workflows onto a shared pool of cloud computers is central to improving job turnaround time, reducing energy costs, and honoring service level objectives (SLOs). Modern production schedulers embedded in systems, such as Kubernetes~\cite{KubernetesDoc2024} and Argo~\cite{ArgoGit}, rely on simple hand-crafted heuristics, such as fair scheduling~\cite{ApacheHadoop} or computing affinities for node and pod selection~\cite{KubernetesDoc2024}. While attractive for their speed and ease of implementation, these heuristics frequently exhibit large optimality gaps when evaluated against exact methods such as Mixed Integer Linear Programming (MILP)~\cite{wang_using_2017} and often fail to exploit recurring structural patterns that surface in production traces. MILPs on the other hand, can deliver optimal schedules but are computationally expensive and impractical for large problem instances since workflow scheduling has been shown to be \textit{NP-hard}~\cite{ullman_np-complete_1975}---small changes in the input can lead to large and unpredictable solution times. Therefore, the challenge is to bridge the gap between the speed of a heuristic with the solution quality of MILP-based methods.

Graph Neural Networks (GNNs) have emerged as powerful tools for modeling and reasoning about graph-structured data. Recent successes of using GNNs for predicting solutions to other optimization problems like the Traveling Salesman Problem (TSP)~\cite{joshi_efficient_2019}, Vehicle Routing Problems (VRP)~\cite{kool_deep_2022}, and imitating strong branching for solving MILPs~\cite{gasse_exact_2019} suggest that learning‑augmented optimization can reduce the long‑standing gap between cheap heuristics and computationally heavy exact methods. Most modern learning-aided solutions for workflow scheduling~\cite{mao_learning_2019},~\cite{zhu_learning_2024},~\cite{song_2023},~\cite{gates_2025} predominantly employ GNNs to represent problem instances, make predictions using Reinforcement Learning (RL) and construct schedules by predicting one decision at a time. While such autoregressive techniques have been shown to perform better than traditional heuristics, they still face some major drawbacks: (i) their inherent sequential inference introduces latency in constructing a feasible solution~\cite{nazari_reinforcement_2018}, and (ii) they have sparse rewards~\cite{jeon2023neural} and lack training signals derived from optimal or near-optimal solutions. Other examples like ~\cite{jeon2023neural},~\cite{qi_one-shot_2025} also use RL to make one-shot predictions of node orders in the workflows. Although the frameworks in these examples make predictions in a non-autoregressive manner, they use heuristic methods for executor assignments and do not have access to high-quality decisions that are derived from an MILP.
 
We introduce \textit{HeatFlow}, an MILP-aided non-autoregressive GNN framework for the Workflow Scheduling Problem (WSP) that can learn to predict (i) the order in which operations need to be worked on in order to maximize resource utilization, and (ii) an allocation of compute resources to workflows. These predictions are decoded by a lightweight heuristic that can enforce relevant constraints in the system, resulting in feasible schedules. Training labels are collected offline from an MILP that incorporates parent–child relationships, data‑movement costs, SLOs, and a host of other constraints in the system.

\begin{figure}[!htbp]
      \centering      
      \includegraphics[width=.5\linewidth]{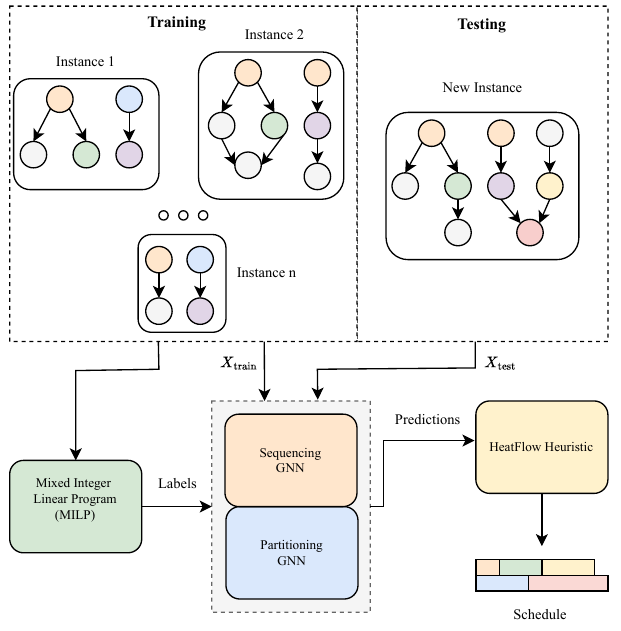}          
    
      \caption{A summary of HeatFlow. Training samples consist of workflow batches with different characteristics that are featurized ($X_{\mathrm{train}}$) to predict labels that are provided by the MILP. The GNN models once trained, return a set of predictions that can be used to build feasible schedules for unseen batches (with features $X_{\mathrm{test}}$) using the HeatFlow Heuristic.}
      \label{fig:summary}
    \end{figure}

Fig.~\ref{fig:summary} depicts the resulting pipeline that blends the best of both worlds: high-quality solutions from patterns developed by the MILP, and quick solution times from heuristics. We demonstrate the effectiveness of our approach on a diverse set of real‑world datasets---Alibaba~\cite{AlibabaClusterData2018} and TPCH \cite{tpch} traces and simulated workflows---SRASearch~\cite{wfcommons}. We also test its performance by running it on a cluster simulated using Kubernetes Without Kubelet (KWOK)~\cite{kwok} and controlled using Kubernetes~\cite{KubernetesDoc2024}. To the best of our knowledge, HeatFlow is the first learning-augmented scheduler for batched cloud workflows to use MILP-derived supervision to train GNNs that jointly predict pairwise task-ordering and executor co-assignment relations in a single forward pass.

The remainder of the paper is organized as follows. Section \ref{sec:related_work} surveys some approaches that are related to our work. Section \ref{methodology} in particular contains a description of the problem (\ref{problem}), set of assumptions (\ref{assumps}), a description of the MILP (\ref{milp}) that is used to generate training labels for the GNN and the heuristic (\ref{hh}) that incorporates predictions from the GNN to create a feasible schedule. Section \ref{exp} includes details about the datasets used (\ref{data}), some comparison baselines (\ref{baselines}), and implementation details (\ref{gnn_eval}). Section \ref{results} contains results obtained by testing HeatFlow along various dimensions. Section \ref{conclusion} summarizes the work along with limitations and some future research directions.

\section{Related Work}
  \label{sec:related_work}
  \subsection{Heuristic Methods}
    Heuristics have been the most widely used approach to solving the WSP. Some common examples include the Round Robin/Fair (RR)~\cite{ApacheHadoop} that have origins in scheduling tasks for effective CPU management in computers. Most of these approaches have been developed by considering some simple characteristics of the system, such as the processing times of tasks (Shortest Processing Time Heuristic), critical path times (Weighted Shortest Critical Path Time Heuristic) or the time at which jobs are required to be finished (Earliest Due Date Heuristic) to make decisions. One way to improve heuristics is to learn the priority rule itself.~\cite{ferreira_2022} used scheduling knowledge to guide the search for interpretable rules that reduce tardiness in dynamic job shops. Their rules performed well across different levels of shop utilization and due-date tightness. A second approach is to improve a schedule through local search as seen in~\cite{wang_alidaee_2019} where tabu search was used to minimize total weighted completion time on unrelated parallel machines. Despite their simplicity and speed, empirical evidence suggests that such heuristics can produce schedules that deviate considerably from the optimum~\cite{wang_using_2017}.
    
  \subsection{Approximation Algorithms}

  Approximation algorithms provide polynomial-time solutions together with
  worst-case guarantees, but the available guarantees generally apply to restricted versions of the workflow scheduling problem. For nonpreemptive scheduling on identical parallel machines with precedence constraints and the total weighted completion-time objective,~\cite{queyranne_schulz_2006} developed an LP-based list-scheduling algorithm with an approximation ratio of 4 in the presence of precedence delays; for precedence constraints without delays, their analysis gives a ratio of \(4-2/|M|\).~\cite{li_2020} subsequently improved the guarantee to \(2+2\ln 2+\epsilon<3.387+\epsilon\).~\cite{jager_2018} also proposed a result that includes release dates and precedence delays. 
  To the best of our knowledge, no existing approximation algorithm simultaneously captures all of the constraints considered in HeatFlow. Besides, it is unlikely that the constant-factor bound will be sufficiently tight to engender confidence for the practitioner. 
  
  \subsection{Exact Methods}
      
  Workflow Scheduling can be considered a generalized version of the popular Job Shop Scheduling Problem (JSSP)~\cite{lenstra_elements_2020} that has previously been shown to be \textit{NP-hard}~\cite{gary_sethi_1976}. Exact methods for the JSSP such as Dynamic Programming (DP)~\cite{van_hoorn_note_2015} and MILPs~\cite{jssp_1960,jssp_1989} been explored in the past, but at the expense of high solve times for large inputs. The coupling between machine assignment and operation sequencing also arises in integrated process planning and scheduling.~\cite{barzanji_2020} formulated a logic-based Benders decomposition in which the master problem selects a process plan and assigns operations to machines, and the subproblem sequences those operations to minimize makespan. 
  
  MILP approaches have also been proposed for workflow scheduling~\cite{wang_using_2017},~\cite{mohammadi_integer_2018}. In particular,~\cite{wang_using_2017} proposes a discrete-time MILP where scheduling decisions are made within defined slots of time, with the objective of minimizing the cost of operating a cluster.~\cite{mohammadi_integer_2018} advance cost-aware workflow scheduling by formulating the problem as a set of MILPs tailored to multi-cloud environments, where resource heterogeneity and provider quotas complicate conventional single-cloud models. In a related edge-computing setting,~\cite{jeong_2024} use robust optimization to determine where to place application instances and how to route requests to them so that service latency remains within a prescribed limit under uncertain network delays. Although techniques such as these can provide optimal solutions, even for relatively small problem instances, they can take a substantial amount of time to arrive at solutions that are close to the optimal, and are therefore not practically feasible. We therefore need to look for a common ground between heuristics and exact methods---where we can use the strengths of both approaches to formulate solutions that are near-optimal, while being computationally efficient.  This balance is precisely one of the areas of focus in the field of Machine Learning for Combinatorial Optimization~\cite{bengio_machine_2021}.
    
  \subsection{Machine Learning for Combinatorial Optimization}
  
  Machine learning methods to solve the JSSP~\cite{weckman_neural_2008},~\cite{kotary_jssp_2022}, TSP~\cite{joshi_efficient_2019}, VRP~\cite{nazari_reinforcement_2018}, and many other combinatorial optimization problems have shown promising results in terms of optimality gaps and solution times. More recently, GNNs have particularly been used to approximate solutions to \textit{NP-hard} combinatorial optimization problems. GNNs are a class of neural networks that operate on graph-structured data. Broadly, they have been used as a tool~\cite{bengio_machine_2021},\cite{cappart_combinatorial_2023} in the following ways: (i) alleviate the computational burden of a solver or combinatorial algorithm and provide quick approximate solutions as seen in~\cite{khalil_morris_lodi_22},~\cite{han_gnn-guided_2023} for predicting values of variables in MILP instances, imitating strong branching decisions in the Branch \& Bound Algorithm \cite{gasse_exact_2019}, solving the TSP and VRP from previously computed near-optimal solutions~\cite{kool_deep_2022}, and many other examples. (ii) Alternatively, they have been used to find better ways of making decisions when expert knowledge is not satisfactory as seen in~\cite{etheve_reinforcement_2020} for variable selection in the Branch \& Bound algorithm,~\cite{kallestad_general_2023} for learning hyperheuristic frameworks for a wide variety of combinatorial optimization problem and many other examples.
  
  Another research direction that has emerged under setting (i) is the use of GNNs in a supervised non-autoregressive manner to construct solutions to combinatorial optimization problems in a single inference by assuming conditional independence among decision variables~\cite{joshi_efficient_2019}, \cite{fu_generalize_2021}. The key idea is to use GNNs to aid the decision-making process by predicting a ``heatmap" of decisions that are more likely to be a part of the optimal solution. Since using raw heatmap values can lead to infeasible solutions, there have been different approaches to decoding the heatmap in order to produce feasible solutions~\cite{kool_deep_2022}. HeatFlow is inspired by this line of work by experimenting the use of GNNs in a non-autoregressive manner to predict a heatmap of sequencing and partitioning decisions that are decoded using a lightweight heuristic to produce feasible schedules.

  \subsection{Machine Learning for Workflow Scheduling}
  
  Most ML-based solution techniques used to solve the workflow scheduling problem~\cite{mao_learning_2019},~\cite{song_2023},~\cite{gates_2025} use GNNs along with RL to make sequential or autoregressive predictions. In contrast, \cite{jeon2023neural,qi_one-shot_2025} use reinforcement learning to predict priorities for all workflow nodes in one shot, after which hand-crafted list-scheduling or earliest-finish-time heuristics perform resource assignment. Other methods are closer to HeatFlow in their use of optimization-derived supervision but address different scheduling problems.~\cite{siren_2023} uses constraint-programming solutions to train a GNN that jointly predicts task start times for the resource-constrained project scheduling problem, followed by a schedule-generation procedure that restores feasibility. Similarly,~\cite{kotary_jssp_2022} train a feed-forward neural network using solver-generated solutions to jointly predict operation start times for the job-shop scheduling problem. These studies establish that one-shot prediction and solver-derived supervision hold promise, but their combination has not been previously explored in the context of cloud workflow scheduling.

\section{Methodology}\label{methodology}
In this section, we introduce and describe the main components of HeatFlow, that have been illustrated in Fig.~\ref{fig:summary}. We first present the problem formulation along with underlying assumptions in Sections \ref{problem} and \ref{assumps}. Next, we describe how the system can be modeled as a MILP in Section \ref{milp}, using which we generate training labels for the GNNs. We then describe the GNN architecture in Section \ref{gnn}, detailing how it predicts a decision heatmap for sequencing and partitioning decisions in Sections \ref{seq} and \ref{partition}. We conclude this section by describing the HeatFlow Heuristic that helps create feasible schedules with the aid of the GNNs in Section~\ref{hh}.
\subsection{Problem Formulation}\label{problem}         
    The input to the Workflow Scheduling Problem (WSP) is a batch or set of workflows $B = \{G_1, G_2, \ldots, G_k\}$, where every workflow in the set can be represented as a Directed Acyclic Graph (DAG). Each workflow $G_i = (O_i, E_i) \hspace{2 pt}, \forall i\in [k]$, where $O_i$ is the set of operations and $E_i$ is the set of edges in DAG $i$. Each node $o \in O$, where $O$ is the set of all operations, represents an operation in the workflow, and each edge $(i, j) \in E$, the set of all edges across workflows, represents a dependency between tasks $i$ and $j$. Tasks have processing times $T_o \in\mathbb{R}, \hspace{2 pt}\forall o \in O$. The set of all executors is given by $M$ and $|M| << |O|$. Executors are assumed to be homogeneous with respect to their resource capacities. A moving/data transfer cost is incurred if executors switch between parent-child pairs of operations defined in $B$. The objective is to find a schedule that minimizes the total weighted completion time, subject to constraints that are a part of the system. The completion time of a workflow is the time at which the final operation in the workflow finishes execution. The total weighted completion time is given by the sum of the completion times across all workflows in the batch weighted by the ``importance'' or priority of the workflow.

    Operations in the input batch of workflow DAGs have a predefined sequence or partial order $P = (O, \leq)$, where $\leq$ is the transitive closure defined across all workflows in the batch. The question would therefore be to determine a total order on $O$ to account for pairs of operations that are undefined in $P$. We can see that a  total order can be constructed using operation start times $s: O\rightarrow \mathbb{R}$ for operations in the schedule since for all $i,j,k \in O$,
    \begin{align}                
      \label{to1} s(i) \leq s(j) \text{ and } s(j) \leq s(k) \implies s(i) \leq s(k),\\[5pt]
      \label{to2} s(i) \leq s(j) \text{ and } s(j) \leq s(i) \implies s(i) = s(j), \\[5pt]
      \label{to3} s(i) \leq s(j) \text{ or } s(j) \leq s(i),
    \end{align}    
    where \eqref{to1} through \eqref{to3} are properties that any total order must satisfy. We explore the use of a GNN that is trained on a dataset of near-optimal total orders, generated using a MILP, to predict total orders in unseen batches. Additionally, given the set of executors $M$, along with parent-child moving costs, the second set of decisions would be to predict a near-optimal way to partition all operations in $O$ such that each partition is worked on by a single executor. We propose the use of a second GNN that is trained on a dataset of near-optimal partitions from an MILP to predict partitions in unseen batches of workflows that can contain varying numbers of executors.
    \subsection{Assumptions}\label{assumps}
      Workflow Scheduling is an online problem due to the continuous arrivals and departures of user-submitted workflows over time~\cite{mao_learning_2019}. In order to model the system using an MILP, the problem is assumed to have batched arrivals---observations are made in batches, at discrete intervals of time, and decisions are to be taken based on whatever information is contained in each batch. This approach is particularly useful in systems like AWS Batch~\cite{amazon} and Google Cloud Batch~\cite{google} where users can submit an array job, or a host of workflows at once. Each batch captures user-submitted requests or workflows that can be scheduled, along with all of the available executors. HeatFlow would particularly be suitable for recurring batch workflows executed on a dedicated standardized worker pool. Representative examples include periodic ETL and database-analytics pipelines, containerized scientific workflows, and CI/CD pipelines in which each DAG node is a non-malleable operation that can be assigned to an exclusive worker or scheduling slot. Operation durations in such settings can often be estimated from historical executions. The following additional assumptions have been made.
      \begin{enumerate}          
          \item Workflows include user-defined precedence relationships that must be adhered to in any feasible schedule.
          \item Every workflow has one dummy head operation and one dummy tail operation that do not consume any resources and run for zero time. Note that moving costs are not incurred when executors switch between dummy operations and their immediate successors or predecessors. 
          \item All operations have single start and finish events respectively.
          \item An operation that is running cannot be preempted or stopped before completion. We note that it is possible for a human to interrupt operations in real-life. Once interrupted, whatever remains to be completed constitutes a new ``batch'' of workflows.
          \item Durations of operations are known and deterministic.
          \item Executor resources are homogeneous or assumed to be of the same type.
          \item Every operation can be worked on by a single executor. This implies that an operation cannot be further partitioned into sub-operations. Note that this assumption applies at the level of a single operation or to each node in the DAG, whereas parent-child operations pairs can be assigned to different executors.
          \item Every executor can work on a single operation at any given time. This assumption is made for two reasons: (i) operations are assumed to be large enough to require the entire compute resources of an executor, due to which, it would not have the capacity to work on multiple operations simultaneously, and (ii) it would be difficult to predict the performance of an executor when working on multiple operations at the same time.
          \item Moving costs are incurred when executors switch between parent-child pairs of operations; they can be modeled in the following ways: (i) as a fixed/constant overhead for every switch to establish a connection between executors, or (ii) as a function of the amount of data or duration of the parent node, or (iii) as a random variable $C \sim U[a,b]$ for suitably chosen $a,b \in \mathbb{R}$. Option (i) has been chosen for our model. Although schedules can vary as a function of the manner in which moving costs are defined, the workings of our proposed algorithm would remain the same.
          \item Workflows have user-defined soft deadlines. In other words, in the event that a workflow is not completed by the deadline defined in its SLO, a penalty is incurred.
      \end{enumerate}

    \subsection{Mixed Integer Linear Program}\label{milp}
    
    \begin{table}[!htbp]
    \linespread{1}\selectfont
      \centering                  
      \begin{tabularx}{0.9\linewidth}{ c X }
          
        \toprule
        \textbf{Parameter} & \textbf{Description}\\              
        
        \midrule
        
        $B$         & A batch of $k$ workflows: \(\{G_1, G_2, \ldots, G_k\}\) \\
        
        $E$         & Set of precedence edges across all workflows in $B$ \\

        $O$         & Set of operations across all workflows in $B$\\

        $M$         & Set of executors available for scheduling \\
        
        $O_h$       & Head operations---set of operations \(o \in O\) without any predecessors, i.e., \(\mathrm{pred}(o) = \varnothing\) \\
        
        $O_l$       & Tail operations---set of operations \(o \in O\) without any successors, i.e., \(\mathrm{succ}(o) = \varnothing\) \\

        $R_i$       & Ready time for all operations in workflow $G_i \; \forall i\in[k]$ \\
        
        $T_o$       & Processing time for operation \(o \in O\) \\
        
        \(\alpha\)  & Moving cost incurred when an operation and its immediate successor are processed by different executors\\
        
        $w_i$       & User-specified weight/priority for workflow \(G_i \; \forall i \in [k]\) \\
        
        $D_i$       & Deadline for all operations in workflow \(G_i \; \forall i \in [k]\) \\                          
        \bottomrule
      \end{tabularx}
    \caption{List of Input Parameters}
    \label{tab:milp_params}
    \end{table}
    
    \begin{table}[!htbp]
    \linespread{1}\selectfont
      \centering                  
      \begin{tabularx}{.9\linewidth}{ c c X }
          
        \toprule
        \textbf{Variable} & \textbf{Type} & \textbf{Description}\\        
        \midrule                
        $s_o$ & Continuous & Start time for operation \(o \in O\) \\
        $f_o$ & Continuous       & Finish time for operation \(o \in O\) \\
        $d_o$ & Continuous       & Delay at node \(o \in O_{l}\) \\
        $\phi_{om}$ & Binary  & Indicates whether operation \(o \in O\) is assigned to executor \(m \in M\): 1 if so, 0 otherwise\\
        $\psi_{oo'}$   & Binary & Indicates whether operation $o\in O$ precedes $o'\in O$ on some executor: 1 if so, 0 otherwise\\
        $y_{oo'}$ & Continuous & Indicates if executors switch between parent-child operations: 1 if so, 0 otherwise.\\
        \bottomrule
      \end{tabularx}
    \caption{List of Variables} 
    \label{tab:milp_vars}
    \end{table}
    
    \begin{table}[!htbp]
    \linespread{1}\selectfont
    \centering        
    \small
    \setlength{\tabcolsep}{3pt}
    \begin{tabular}{@{}lccrcr@{}}
      \toprule
      \textbf{Dataset}
      & \makecell{\textbf{Percentage}\\\textbf{Reached}\\\textbf{Optimality (\%)}}
      & \makecell{\textbf{Percentage}\\\textbf{Reached}\\\textbf{Time Limit (\%)}}
      & \makecell{\textbf{Solve}\\\textbf{Time (s)}}
      & \makecell{\textbf{Geometric}\\\textbf{Mean}\\\textbf{Solve Time (s)}}
      & \makecell{\textbf{Optimality}\\\textbf{Gap (\%)}} \\
      \midrule

      TPCH
      & 53.39
      & 46.61
      & 894.49 $\pm$ 871.98
      & 117.57
      & 3.67 $\pm$ 7.18\\

      Alibaba
      & 56.85
      & 43.15
      & 847.67 $\pm$ 861.75
      & 119.06
      & 2.10 $\pm$ 5.03\\

      SRASearch
      & 13.59
      & 86.41
      & 1568.66 $\pm$ 590.71
      & 1023.05
      & 32.38 $\pm$ 24.79\\

      Mixed
      & 28.45
      & 71.55
      & 1306.24 $\pm$ 789.60
      & 449.26
      & 17.35 $\pm$ 20.48\\

      \bottomrule
    \end{tabular}
  \caption{Solver Statistics from Gurobi}\label{tab:solver_stats} 
  \end{table} 
    An MILP inspired by~\cite{xu_solving_2013} and~\cite{wang_using_2017} is formulated to collect near-optimal solutions with the objective of minimizing the total weighted job completion time. A distinguishing feature of this model is its continuous time framework that allows for finer control over every operation's start and end times. A list of parameters along with variables that are required to define the MILP are shown in Tables \ref{tab:milp_params} and \ref{tab:milp_vars}, respectively.
    
    \begin{align}
      \min \quad & \sum_{o\in O_{l}} w_{o} \Bigl(f_{o} - R_{o} + d_{o}\Bigr) \nonumber\\      
      \mathrm{s.t.} \quad       
      & \sum_{m\in M} \phi_{om} = 1, \quad \forall\, o\in O \label{milp1}\\
      & s_{o} \ge R_{o}, \quad \forall\, o\in O_{h}\label{milp2}\\
      & s_{o'} \ge f_{o} + \alpha y_{oo'}, 
          \quad \forall\, (o,o')\in E \label{milp3}\\
      & y_{oo'} \ge \phi_{om} - \phi_{o'm}, 
          \quad \forall\, (o,o') \in E, \; m\in M \label{milp4}\\
      & y_{oo'} \ge \phi_{o'm} - \phi_{om}, 
          \quad \forall\, (o,o') \in E, \; m\in M\label{milp5}\\
      & f_{o} = s_{o} + T_{o}, \quad \forall\, o\in O \label{milp6}\\
      & s_{o'} - f_{o} \ge \Bigl(\psi_{oo'} + \phi_{om} + \phi_{o'm} - 3\Bigr) P,\label{milp7}\\ 
      &\forall\, o,o'\in O, \; m\in M \nonumber\\
      & \psi_{oo'} + \psi_{o'o} = 1, \quad \forall\, o,o'\in O, o\neq o' \label{milp8}\\
      & d_{o} \ge f_{o} - D_{o}, \quad \forall\, o\in O_{l} \label{milp9}\\
      & 0 \le y_{oo'} \le 1 \quad \forall (o,o') \in E \nonumber\\
      & \psi_{oo'}, \phi_{om} \in \{0,1\} \quad \forall\, o,o'\in O, o \neq o', m\in M \nonumber\\
      & s_o, f_o, d_o \in \mathbb{R}_+ \quad \forall\, o\in O \nonumber
  \end{align}  
 
 The objective is to minimize the total weighted completion time $\sum_{o\in O_l}w_{o}(f_{o}-R_{o})$, with an additional tardiness penalty equal to $\sum_{o\in O_l}w_{o}d_{o}$ added for any delays in the completion of workflows. Constraint \eqref{milp1} ensures that every operation is processed by a single executor; it is related to the assumption that operations cannot be further divided into smaller entities. Constraint \eqref{milp2} ensures that workflows start running only after their user-defined ready times; this is useful while scheduling periodic or recurring workflows. Constraint \eqref{milp3} ensures that all non-head operations start only after their parents have finished execution. A moving cost or penalty of $\alpha$ is added if the parent and child operations are processed by different executors. It is assumed here that if there are multiple switches in executors between an operation and its parents, data from each parent's executors can be transferred to the child's executor in parallel. Note that although every operation can be assigned to a single executor, parent-child pairs can have different executors, with the added moving cost. Constraints \eqref{milp4} and \eqref{milp5} ensure that the continuous variable $y_{oo'}$ is set to 1 only when operations $o$ and $o'$ are processed by different executors. In the case when $o$ and $o'$ are processed by the same executor, we get $y_{oo'} \geq 0$, due to which $y_{oo'}$ is set to 0, since the objective is to minimize the total weighted completion time. In the case when $o$ and $o'$ are processed by different executors, we get $y_{oo'} \geq 1$ and $y_{oo'} \geq -1$, which automatically sets $y_{oo'}$ to 1. Constraint \eqref{milp6} ensures that once an operation starts, it finishes exactly after the specified duration has elapsed. Constraint \eqref{milp7} ensures that at any given time, only one operation is being worked on by any executor. In other words, the start time of $o'$ is dependent on the finish time of $o$ only when: (i) $\phi_{om} = \phi_{o'm} = 1$: both $o$ and $o'$ are assigned to the same executor, and (ii) $\psi_{oo'} = 1$: whether $o$ precedes $o'$ on the same executor. When either (i) or (ii) is not satisfied, for a sufficiently large $P \in \mathbb{R_{+}}$, the constraint becomes redundant. Constraint \eqref{milp8} indicates that either $o$ precedes $o'$ or $o'$ precedes $o$ on some executor. Constraint \eqref{milp9} evaluates the magnitude of delay for every workflow in the batch. The MILP can be solved using commercial solvers such as Gurobi~\cite{gurobi} or CPLEX~\cite{ibm}. Solutions from the solver contain a total order on all operations and a partitioning such that each partition is worked on by a single executor. We see from Table \ref{tab:solver_stats} that solving all instances to optimality in a reasonable amount of time is not possible. We therefore set a time limit of 1800s per instance and use the best feasible solution to train HeatFlow. Therefore, ``gap'' throughout the paper refers to the gap relative to the best incumbent solution found by Gurobi within our set time limit.
 \subsection{Graph Neural Network Architecture}\label{gnn}
  
  HeatFlow decomposes scheduling into two pairwise prediction tasks. For every pair of operations, we use a sequencing GNN to estimate whether one should be processed before the other, while another GNN is used to predict whether the pair should preferably be processed by the same executor. Both GNNs use the same graph representation, but are trained independently using different labels extracted from the same MILP schedule. They do not directly exchange predictions or hidden representations. Instead, their outputs are coupled by a decoder: partitioning predictions determine preferred co-location groups, while sequencing predictions rank the currently eligible operations within the scheduling frontier. The decoder combines these two signals while enforcing all the constraints in the system.
  
  While MILPs can help us provide the optimal solution or its close approximation $x^{*} \in \mathcal{X}_{b}$ the set of feasible solutions, it is not reliable in practice for different types of inputs. Additionally, most cloud systems in practice work on same or similar structured workflows\cite{tian_characterizing_2019}; using MILPs to repeatedly solve such instances would be time consuming and resource-heavy. Machine learning models can help leverage on this similarity by learning a parameterized distribution over the solution space. GNNs in particular would be suitable since the WSP has graph-structured inputs, and more importantly---are known to be flexible~\cite{hamilton_graph_2022} in terms of handling different-sized input graphs which is helpful in practice where workflows of varying shapes and sizes can be submitted to a cluster. In this work, we assume the presence of optimal or high-quality solutions obtained from the MILP described in Section \ref{milp} for each training instance using which can train the GNN through supervised learning---similar to the approaches in~\cite{sun_difusco_2023} and~\cite{kool_deep_2022}. The goal is to separately align the distributions of the sequencing and partitioning decisions made by the GNN with the MILP solutions by minimizing the negative log likelihood of the labels. Although training labels can be computationally expensive to collect, the whole process is required to be done only once and can be performed in advance. For large inputs, the solver can have a time limit to prevent it from taking an indefinite amount of time to arrive at a reasonably good solution. The graph-structured input data consists of the following: (a) node features, and (b) message passing edges.
    
    Node features are denoted by $\mathbf{X} \in \mathbb{R}^{O \times d_{\mathrm{in}}}$ where $d_{\mathrm{in}}$ is the input feature dimension. In particular, every node's feature vector includes the following: (i) its processing time $T_o$, (ii) a categorical indicator for whether the operation is a head operation, (iii) a categorical indicator for whether the operation is a tail operation, (iv) stage/number of hops from the head node, (v) number of successors, (vi) workflow priority or weight, (vii) critical path duration---sum of the durations of operations in the critical path from a given node, (viii) critical path length---number of hops from a given node to reach the final node in the critical path, (ix) workflow ready time, (x) workflow deadline, (xi) number of executors in the batch. All features are normalized to be in $[0,1]$ using a min-max scaler to ensure a stable training process.            
    
    Message passing edges (described using the adjacency matrix $\mathbf{E}$) for the computation graph include the set of precedence edges that are a part of the input, along with a set of randomly chosen edges from the antichain of $B$ to ensure that messages get passed (i) between different workflows in the batch, and (ii) between pairs of operations from different stages within the same workflow. The antichain of a partially ordered set of operations $O$ is a subset $A \subseteq O$ where any of pair of distinct elements $a,b$ $\in A$ is incomparable.        
    
    We employ the architecture from~\cite{lu_boosting_2025} that uses a single Graph Attention~\cite{gat} layer (denoted as $\mathrm{GAT}(.)$) followed by multiple Residual Gated Graph Convolutional layers (denoted as $\mathrm{RGGCN}(.)$, also used in~\cite{joshi_efficient_2019}) to separately perform edge predictions for both sequencing and partitioning of operations. Through this architecture, every node in the batch leverages a self-attention mechanism to dynamically weigh the importance of neighboring nodes using the GAT layer and pass that information to the convolutional layers. Node embeddings from the final convolutional layer are then fed to a multi-layer perceptron (MLP) along with a final sigmoid activation to obtain ``heat'' or probability values.    
    The initial representation of the graph $\mathbf{H}^{(0)}$ is the feature matrix $\mathbf{X}$ that gets transformed to $\mathbf{H}^{(1)}$ by passing through a GAT layer with multiple heads that help determine node affinities. The node embeddings then get transformed using a series of RGGCN layers to obtain the final node embeddings. In particular, if there are a total of $L$ GNN layers, every intermediate representation $\mathbf{H}^{(\ell)}$ for $\ell \in \{2, \ldots, L\}$ is computed using the RGGCN layers. All GNN layers include batch normalization (BN) and dropouts~\cite{srivastava_dropout_2014} to stabilize training, ReLU activations for capturing non-linearities~\cite{relu_2011} along with skip connections to ensure that important information from the initial layers gets passed through. This can be summarized as follows:
    \begin{gather}      
      \mathbf{H}^{(0)} = \mathbf{X}, \\[4pt]
      \mathbf{H}^{(1)} = \mathbf{H}^{(0)} + \mathrm{ReLU}\Big(\mathrm{BN}\Big(\mathrm{GAT}(\mathbf{H}^{(0)}, \mathbf{E})\Big)\Big),\\[4pt]
      \mathbf{H}^{(\ell)}
      \,=\, 
      \mathbf{H}^{(\ell - 1)} + \mathrm{ReLU}\Big(
      \mathrm{BN}\Big(\mathrm{RGGCN}(\mathbf{H}^{(\ell - 1)}, \mathbf{E})
      \Big)\Big),\\[4pt]      
      \mathbf{X}_{\mathrm{GNN}} = \mathbf{H}^{(L)}.
    \end{gather}
    After obtaining node embeddings from the GNN, the goal is to predict the likelihood of edges. We do this by concatenating the source and destination node embeddings and feeding it through a multi-layer perceptron (MLP) with ReLU activations and a final sigmoid layer to constrain values in $[0,1]$:    
    \begin{gather}           
      \hat{z}_{ij} = \sigma\bigl(\mathrm{MLP}\bigl(\mathbf{X}_{\mathrm{GNN}}[i]\,\Vert\,\mathbf{X}_{\mathrm{GNN}}[j]\bigr)\bigr), \label{gnn:out}            
    \end{gather}
    where $\hat{z}_{ij}$ denotes the ``heat'', or probability of an edge $(i,j) \in \hat{E}$ and $\sigma(.)$ is the sigmoid function, used to convert logits to probabilities. Class imbalances (particularly while predicting partitions of operations, where the percentage of positive labels account for around 20-25\% of the total number of prediction edges) have been handled by sampling equal number of edges with negative labels for each sample. We use the Weighted Binary Cross-Entropy (BCE) loss function to train the GNNs given that it is particularly useful for handling minor class imbalances in the labels. The loss function also has an additional L1 regularization term, inspired by~\cite{lu_boosting_2025} to encourage the GNN to produce sparse predictions. Therefore, a proxy for the MILP from Section \ref{milp} is:
    \begin{gather}
      \min_{\boldsymbol{\theta}} \sum_{b = 1}^{\mathcal{B}}\sum_{(i,j) \in \hat{E}} -\left(w_1z_{ij}^{b}\log(\hat{z}_{ij}^{b}) + w_0(1-z_{ij}^{b})\log(1-\hat{z}_{ij}^{b}) \right) \nonumber\\ 
      + \lambda \hat{z}_{ij}^{b}\\      
      \mathrm{s.t.} \quad \mathrm{Eq.}~\eqref{gnn:out}\nonumber \, \, \forall b \in \mathcal{B}, 
    \end{gather}
    where $w_1$ is the weight for the positive class, $w_0$ is the weight for the negative class , $\lambda \in \mathbb{R}$ is the L1 regularization coefficient and $z_{ij}^{b}$ can either be a sequencing decision or partitioning decision for input batch $b 
    \in \mathcal{B}$ the set of all training instances.
  
  \subsection{Sequencing}\label{seq}
    \begin{figure}[!htbp]
      \centering
      \subfloat[Sequencing\label{fig:gnn_seq}]{%
        \includegraphics[width=.36\linewidth]{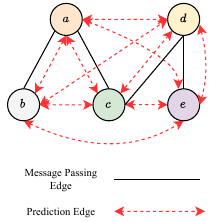}}%
      \qquad\qquad
      \subfloat[Partitioning\label{fig:gnn_assign}]{%
        \includegraphics[width=0.36\linewidth]{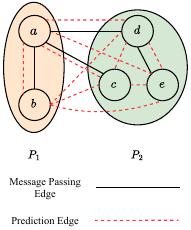}}
      \caption{HeatFlow predictions for a batch of two workflows. Panel (a) shows the pairwise ordering predictions used to sequence the operations in $O$. Panel (b) shows how pairwise co-assignment predictions group the same operations into partitions $P_1$ and $P_2$. Each color identifies a different executor.}
      \label{fig:gnn_predictions}
    \end{figure}
    In order to predict a total order on the set of operations $O$ for a given input instance, the GNN architecture from Section \ref{gnn} has been used to perform binary classifications for all possible permutations of node pairs in the batch. It is required to consider all permutations of node pairs since either node can precede the other, with the exception of edges in the predefined partial order. In other words, the training dataset for each batch includes sequencing labels $z_{ij}^{s}$ from the MILP where:
    \begin{equation}
      z_{ij}^{s} = \begin{cases}
        1 & \text{if } s_{i} \leq s_{j}\\
        0 & \text{otherwise}
      \end{cases}
      \quad \forall \; (i,j) \in \hat{E}_{s}, i \neq j,
    \end{equation}
    where $\hat{E}_{s}$ is the set of sequencing labels. Figure~\ref{fig:gnn_seq} contains a batch of two workflows with a pre-defined partial order $\leq = \{(a,b), (a,c), (d,e)\}$ and a randomly sampled edge $(c,d)$ from the antichain of $B$ represented by the solid black edges; these edges are also used to pass messages between nodes in the GNN and update embeddings. The GNN is trained to predict the presence of the dashed red edges using node features, message passing edges and labels from the MILP.

  \subsection{Partitioning}\label{partition}

    We can see from the structure of the problem in Section \ref{problem} that partitioning decisions are intertwined with sequencing decisions---moving costs are defined between parent-child pairs of operations, which leads to many possible orderings of operations to account for those costs. A greedy assignment heuristic (see Section \ref{baselines}) that packs operations as tightly as possible based on the frontier of operations, executor wall-clock times and moving costs, lacks the foresight needed to account for decisions made in the future. An MILP on the other hand, tries to minimize moving costs by accounting for all operations in the batch. Refer to Section \ref{ablation} to see the impact of making learning-based partitioning decisions.
    
    In order to partition the set of operations $O$ for a given input instance such that each partition is worked on by a single executor, the GNN architecture from Section \ref{gnn} is used to create a separate prediction model to perform binary classifications for all combinations of node pairs in the batch. The training dataset for each batch includes partitioning labels $z_{ij}^{p}$  from the MILP:
      \begin{equation}
        z_{ij}^{p} = \begin{cases}
          1 & \text{if } \phi_{im} = \phi_{jm} = 1\\
          0 & \text{otherwise}
        \end{cases}
        \;\;\;\forall \; (i,j) \in \hat{E}_p, i \neq j, m \in M, 
      \end{equation}
    where $\phi_{im}$ is the binary variable from the MILP that indicates whether operation $i$ is assigned to executor $m$ (Refer to Table \ref{tab:milp_vars}). As seen in Fig.~\ref{fig:gnn_assign}, a GNN is trained to make predictions using node features, message passing edges and labels from the MILP the presence of the dashed red edges, indicating whether the corresponding pair of nodes is assigned to the same executor. Partitions are created by setting a threshold where edges with heat values greater than or equal to the threshold are included. Each partition can then be assigned to an executor in a round-robin fashion until all executors are exhausted, as described later in Algorithm \ref{alg:heat}.
  \subsection{The Decoder}\label{hh}
    
    Predictions for the sequencing of operations cannot be used in their raw form to create a feasible schedule since the GNN can return a set of decisions that do not preserve acyclicity. Consider a scenario from the example in Fig.~\ref{fig:gnn_seq} where the GNN predicts the presence of the dashed red edges $c\rightarrow b, b \rightarrow e$, and $e \rightarrow c$. It is evident here that this set of edges creates a cycle, which leads to infeasibility. In order to resolve such issues, we propose a GNN-aided heuristic/decoder that incorporates predictions for sequencing and partitioning of operations to create a feasible schedule. The output distribution from the GNN can aid the heuristic by setting thresholds on heat values and filtering out a subset of the predictions---we set thresholds $\tau_s, \tau_p \in [0,1]$ for the sequencing and partitioning predictions, respectively. Predictions with heat/probability values greater than or equal to the thresholds are included in the final pool of predictions. Step size is defined as the difference in threshold (probability) values between two consecutive iterations in Algorithm \ref{alg:heat}. We run the algorithm for all pairs of threshold combinations in the range $[0.4, 1]$ with a suitably chosen step size $h \in \{4, 5, 10, 15, 20, 25\} \times 10^{-2}$. Thresholds lower than 0.4 are not considered since those decisions are likely to not be a discriminative part of the optimal solution.
    
    Algorithm \ref{alg:heat} is divided into four phases: (I) We partition the input batch $B$ such that every operation is worked on by a single executor. For every pair of elements, we check the probability that they belong to the same executor based on the predictions made by the partitioning GNN. If the probability is higher than a set threshold $\tau_p \in [0,1]$, we add an edge between the pair. (II) We then map each partition of operations to a single executor, by considering partitions containing at least two operations, since only then would the partitioning GNN's predictions be useful. Any operation that has not been assigned an executor in this phase, would be greedily assigned one while constructing the schedule. (III) Sequencing scores are then computed for every operation based on the probability that it starts before every other operation in the batch. (IV) The predictions made in (I) and (III) are assimilated to create a feasible schedule. Operations are picked greedily based on their sequencing scores and either assigned to what was determined in (II) or greedily assigned to an executor with the smallest wall-clock time. The frontier is updated by adding successors that can be scheduled at that time, and the process continues until every operation is scheduled. Proposition \ref{prop:correctness} shows how the algorithm always returns feasible schedules $\mathbf{\hat{x}}$ along with its weighted completion time $c_B(\mathbf{\hat{x}})$. Feasibility is essential to ensure that the schedule returned by HeatFlow is comparable to the one returned by the MILP.
    
    \begin{proposition}
      \label{prop:correctness}
      Algorithm \ref{alg:heat} returns feasible schedules for any input batch $B$.
    \end{proposition}

    \begin{proof}
    Let $\hat{\mathbf{x}}$ be the solution returned by Algorithm \ref{alg:heat}. We can say that $\hat{\mathbf{x}}$ is feasible if it satisfies all the constraints from the MILP described in Section \ref{milp}. Consider the case where $\phi(o) = m_1$ and $\phi(o) = m_2$ for some $o\in P_k$, $m_1\in M$ and $m_2\in M$. Step (II) of the algorithm checks if there exists an unassigned executor and assigns all operations in $P_k$ to that executor. In the case where $M = \emptyset$, it greedily assigns the operation to the executor with the smallest wall-clock time, as seen in \texttt{greedy\_assign()}. By definition, an operation can only belong to one of the partitions in $\mathcal{P}$, ensuring that $m_1 = m_2$, thereby satisfying Constraint \eqref{milp1}.

    We now show that picking \textit{any} node in the frontier satisfies all of the remaining constraints. Let $\mathcal{F}_0:=O_{h}$ be the set of frontier nodes at time 0, the time when the first set of decisions is to be made. Let $\hat{o}_0\in \mathcal{F}_0$ be the chosen operation. We can see that $\mathcal{F}_0$ forms an antichain of $B$, implying that picking any operation does not violate precedence constraints in \eqref{milp3}. Further, in \texttt{assign()} and \texttt{greedy\_assign()}, $\hat{o}_0$ gets assigned to an executor by accounting for its ready time in Constraint \eqref{milp2}, moving costs in Constraints \eqref{milp3}-\eqref{milp5}, and duration in Constraints \eqref{milp6} and \eqref{milp7}. \texttt{update\_frontier()} then proceeds to add all successors of $\hat{o}_0$ that can be scheduled to the frontier, such that $\mathcal{F}_1 := \mathcal{F}_0 \backslash\{\hat{o}_0\}\cup \mathrm{Succ}(\hat{o}_0)$, further respecting Constraint \eqref{milp3}. It is evident here that $\mathcal{F}_1$ also forms an antichain of $B$. This process continues until all operations are scheduled---ensuring that at any given time $t$, the frontier $\mathcal{F}_t$ forms an antichain of $B$ and that picking any operation from the frontier ensures feasibility.
    \end{proof}
    
    \begin{algorithm}[tbp]
      \linespread{1}\selectfont
      \caption{\textsc{HeatFlow Heuristic}}
      \label{alg:heat}
      
      \Input{%
        Workflow batch $B=(O,E)$, set of executors $M$, $\hat z_{ij}^{s} \,\, \forall \, (i,j)\in \hat{E_s}$, $\hat z_{ij}^{p} \,\,\forall (i,j) \in \hat{E}_p$, thresholds $(\tau_s, \tau_p) \in T$ the set of threshold combinations with step size $h$        
      }    
      
      \Output{%
        Schedule $\mathbf{\hat{x}}\in\mathcal X_B$ and total weighted completion time $c_B(\mathbf{\hat{x}})$}

      \smallskip\hrule\smallskip
      
      \textbf{(I) Partitioning $B$}\;
      $H\leftarrow\varnothing$\;
      \For {$(i,j)\in \hat{E}_p$}
      {
          \If{$\hat z_{ij}^{p}\;\ge\;\tau_p$}{$H\leftarrow H\cup\{(i,j)\}$}

      }
      
      $\mathcal P \leftarrow$ Set of connected components in $H$\
      
      \smallskip\hrule\smallskip
      \textbf{(II) Mapping Partitions to Executors}\;
      $\phi(o) \leftarrow \varnothing \,\, \forall o\in O$\;              
      \For {$P_k\in\mathcal P \; \mathrm{and \; if \;}|P_k| \geq 2, \; M \neq \varnothing$}{                                 
        Select any $m\in M$\;
        \For {$o\in P_k$}{%
            $\phi(o) \leftarrow \{m\}$}
        $M\leftarrow M\setminus\{m\}$\;      
      }              
      \smallskip\hrule\smallskip
      \textbf{(III) Computing Sequencing Scores}\;
      $\omega(o)\leftarrow 0 \,\, \forall o\in O$\;
      \For {$i\in O$}{
          $\omega(i)\leftarrow\displaystyle\sum_{j\in O}\mathbb {I}\bigl(\hat z_{ij}^{s}\ge\tau_s\bigr)$ \text{(Thresholding)}\;        
      }
      
      \smallskip\hrule\smallskip
      \textbf{(IV) Creating a Feasible Schedule}\;
      $\mathcal F\leftarrow O_h$\;
      
      \While{$\mathcal F\neq\varnothing$}{
          $\hat o\leftarrow\arg\max_{o\in\mathcal F}\omega(o)$\;           
          \If {$\phi(\hat{o}) =\varnothing$}{            
            $\mathrm{\texttt{greedy\_assign}(\hat{o})}$\tcp*{\small{smallest wall-clock time, account for $R_{\hat{o}}$, $\alpha$, $T_{\hat{o}}$}}
          }
          \Else{
            $\mathrm{\texttt{assign}}(\hat o, \phi(\hat{o}))$\tcp*{\small{account for $R_{\hat{o}}$, $\alpha$ and $T_{\hat{o}}$}}\;
          }          
          $\mathcal F\leftarrow\mathcal F\setminus\{\hat o\}$\;
          $\mathrm{\texttt{update\_frontier}}()$\ \tcp*{\small{add successors of $\hat o$ to $\mathcal F$ iff their parents are completed}}
      }    
    \end{algorithm}
    
\section{Experiments}\label{exp}

  \subsection{Dataset}\label{data}

    \begin{figure}[!htbp]
      \centering
      \subfloat[]{%
        \includegraphics[width = 0.45\textwidth]{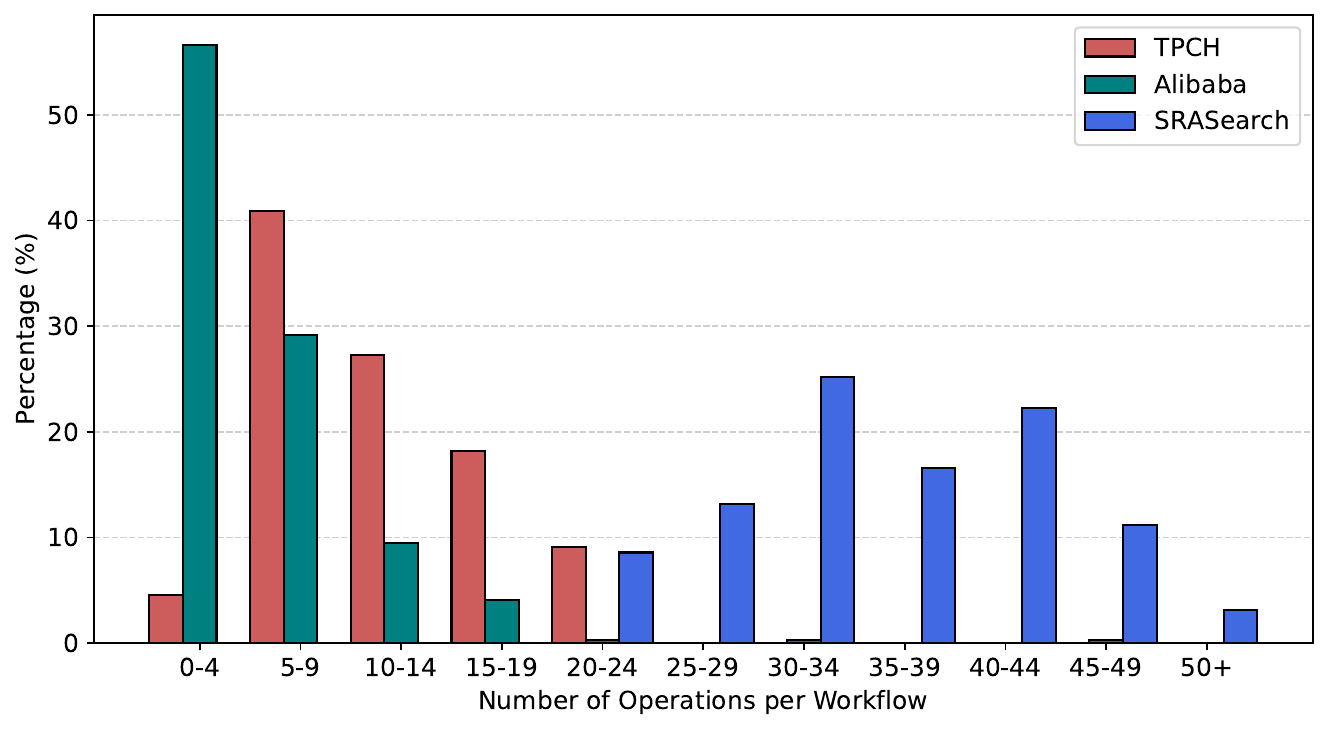}}%
      \subfloat[]{%
        \includegraphics[width = 0.45\textwidth]{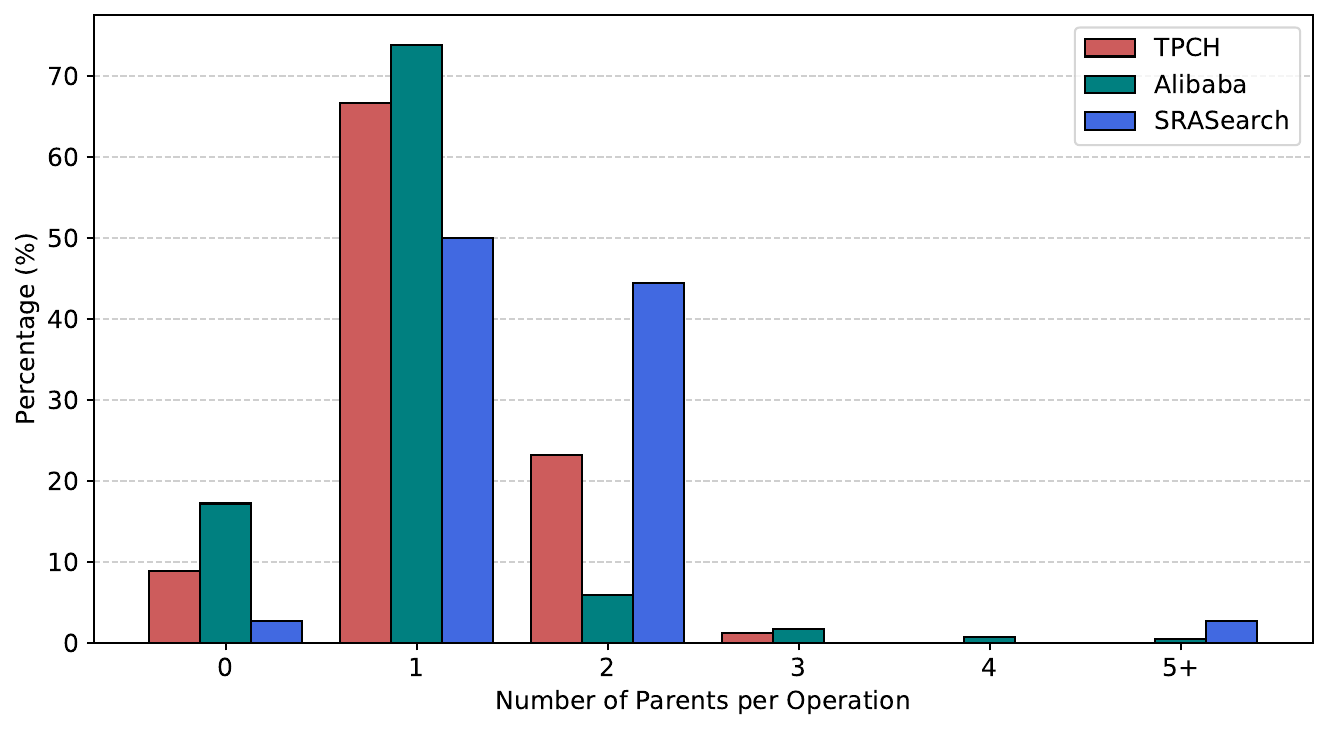}}%
      \par     
      \subfloat[]{%
        \includegraphics[width = 0.45\textwidth]{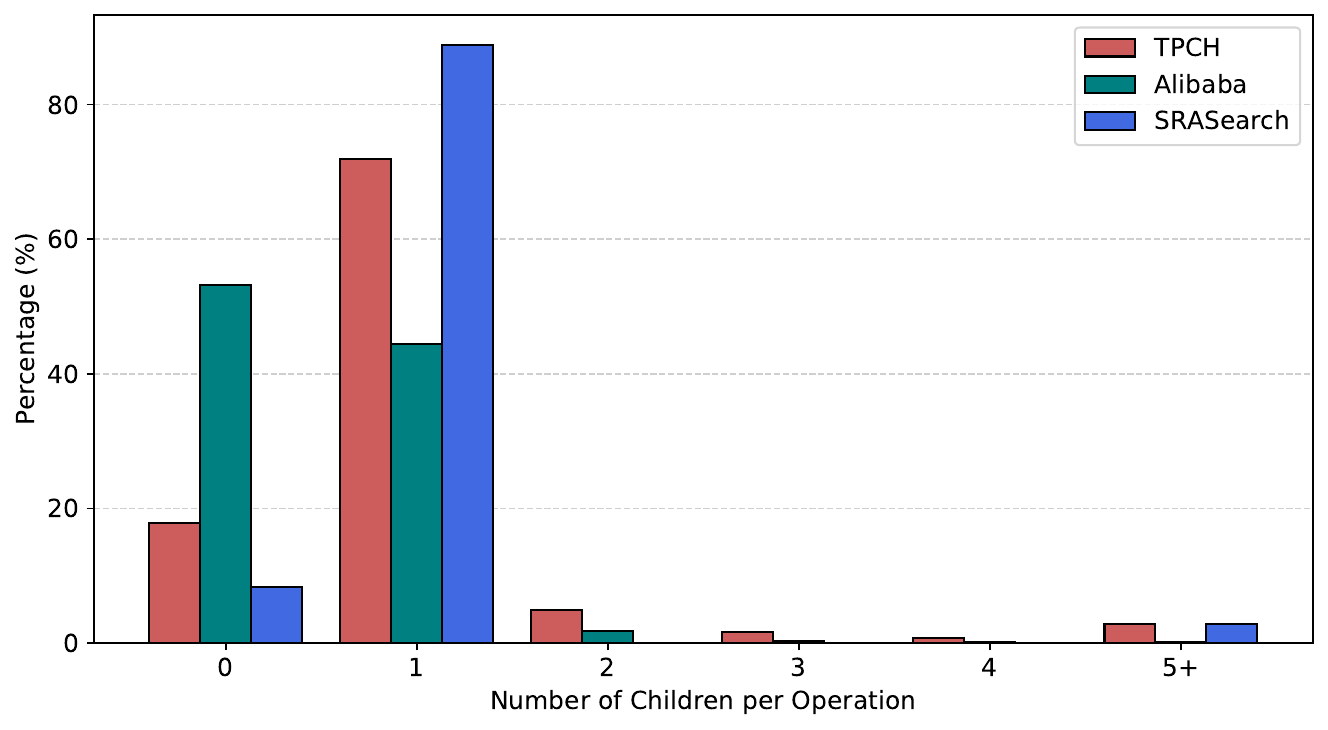}}%
    
      \caption{Summary statistics for the datasets used to validate HeatFlow---(a) number of operations per workflow, (b) number of parents per operation, and (c) number of children per operation.}
      \label{fig:op_stats}
    \end{figure}  

  We evaluate the performance of HeatFlow on two real-world datasets: TPCH~\cite{tpch} queries and Alibaba production cluster traces~\cite{AlibabaClusterData2018}. We have also considered a synthetic dataset that has been generated using WfCommons~\cite{wfcommons}---an open-source platform that can be used to create synthetic workflow samples by analyzing task dependency patterns from real workflow instances. In particular, we have chosen the Sequence Read Archive (SRA) Search workflow instances, which includes data taken from the bioinformatics domain. Workflows from these datasets are used to create batches where each batch can contain anywhere from 50-100 operations and 2-10 executors. To generate each batch, the individual workflow DAGs from the desired dataset are randomly shuffled. The number of executors is sampled uniformly from 2 to 10, while the minimum target batch size and maximum permitted batch size are sampled from 50–60 and 85–100 operations, respectively. Individual DAGs are iteratively added until the minimum target is reached while ensuring that the number of nodes in the batches does not exceed the sampled upper limit. Batches are fed as inputs to the MILP from Section \ref{milp} to generate optimal or high-quality labels for training. A time limit of 1800s is set for each batch to prevent the solver from taking an indefinite amount of time. The label collection process was parallelized using Delta---a cluster that can be used to run multiple jobs across different compute nodes. 

  Figure \ref{fig:op_stats} presents some statistics illustrating the distribution of operations per workflow, number of parents per operation and number of children per operation for each of the TPCH, Alibaba and SRASearch workflows. Alibaba workflows are predominantly small, TPCH workflows contain a mix of small and medium-sized DAGs, while SRASearch workflows are mostly large. In order to simulate a real-world scenario, we have also created a Mixed dataset where the candidate pool contains randomly shuffled workflows from TPCH, SRASearch, and Alibaba, with an equal number drawn from each source to balance their representation. Most nodes in TPCH and Alibaba have shallow parent-child relationships, while SRASearch workflows have more complex dependency structures. The dataset for each type of workflow has a total of 10,000 batches that is split into training, validation and test sets in a 70:15:15 ratio. The training set is used to train the GNNs, the validation set is used to tune hyperparameters and save the best version of the model, while the test set is used for model evaluation.


  \subsection{Baselines}\label{baselines}

    Most workflow schedulers in practice~\cite{ApacheHadoop}, \cite{KubernetesDoc2024} use heuristics or simple rules that rely on expert knowledge that has been collected over time. These heuristics are often simple to implement but cannot guarantee good quality solutions. In this work, we compare the performance of our proposed GNN-based algorithm and a set of baseline heuristics with the solution obtained from the MILP in Section \ref{milp} with a time limit of 1800s/sample. All the baselines contain a greedy assignment heuristic that assigns operations to executors by comparing the wall-clock times of executors after suitably accounting for moving costs. On the other hand, the following heuristics have been considered for sequencing operations:
    \begin{enumerate}      
      \item Shortest Processing Time (SPT): Among the frontier nodes, the operation with the smallest processing time is chosen. The idea here is to prioritize operations that are quick to complete, with the hope that the overall job completion time can be reduced. Note that this can also lead to the starvation of high priority operations with larger processing times, resulting in later completions.      
      \item Maximum Child (MC): Among the frontier nodes, the operation with the largest number of successors is chosen. This method of prioritizing operations can lead to more operations being available for processing during the next scheduling decision (helpful for wide workflows), and can potentially reduce the overall job completion time. However, this can also lead to longer job completion times by not giving importance to higher weighted workflows that are more narrow.       
      \item Weighted Shortest Critical Path Time (WSCPT): Operations in the frontier are ordered based on the ratio of the critical path duration to workflow weight, after which the operation with the smallest ratio is then chosen from the frontier. This heuristic tries to balance resources between workflows by considering their weights and prioritizes operations with shorter critical path durations that can potentially lead to jobs being completed faster.       
      \item Earliest Due Date (EDD): Jobs are sorted in increasing order of their due dates and processed one at a time in that order, while being provided access to all the executors. Operations from the frontier are ordered based on their critical path durations and the one with the shortest duration is picked. This technique can help reduce the number of late jobs, but can lead to sub-optimal results when workflows with higher priorities have later due dates.       
      \item Fair: Operations from the frontier are chosen such that jobs are worked on in a round-robin manner. This method ensures that stages from all workflows in the batch complete in tandem and are given equal importance. Although this might lead to a fairer (in terms of time sharing) allocation of resources than the other heuristics we have chosen to compare, fairness might not always result in better job completion times.      
      \item Random: Operations from the frontier are chosen uniformly at random. This baseline captures the approach where the scheduler does not perform any kind of resource management while selecting an operation.    
    \end{enumerate}

  \subsection{Implementation Details}\label{gnn_eval}

    All experiments were conducted on a server platform with $1\times$NVIDIA A40 (48 GB) GPU, AMD Milan CPU with access to 48 physical cores, and 64 GB RAM. Our code uses Python 3.9.18 and relies on PyTorch 2.2.0, PyTorch Geometric 2.6.1 for the GNN implementations, and CUDA 12.3. All the MILP labels were generated using Gurobi 10.0.1. The model is trained using the Adam optimizer where weights for the BCE loss are computed by considering the inverse class-frequency ratio. The following are the hyperparameter values that are common to both models: dropout rate of 0.3, learning rate of $1\times10^{-3}$ for the optimizer, hidden dimension size of 24 for the GNN and MLP layers, L1 regularization coefficient equal to $2\times10^{-7}$, 8 attention heads for the GAT, 6 RGGCN layers, batch size of 32 and the step size for both GNNs in the HeatFlow Heuristic can be entered by the user. The model is trained for a maximum of 100 epochs and the model with the lowest validation loss is saved and used. For every precedence edge in each batch, two additional edges are sampled from its antichain using Pytorch Geometric's \texttt{negative\_sampling()} function in order to make the message passing more expressive.     

\begin{figure}[!htbp]
  \centering
  \subfloat[]{%
    \includegraphics[width = 0.35\textwidth]{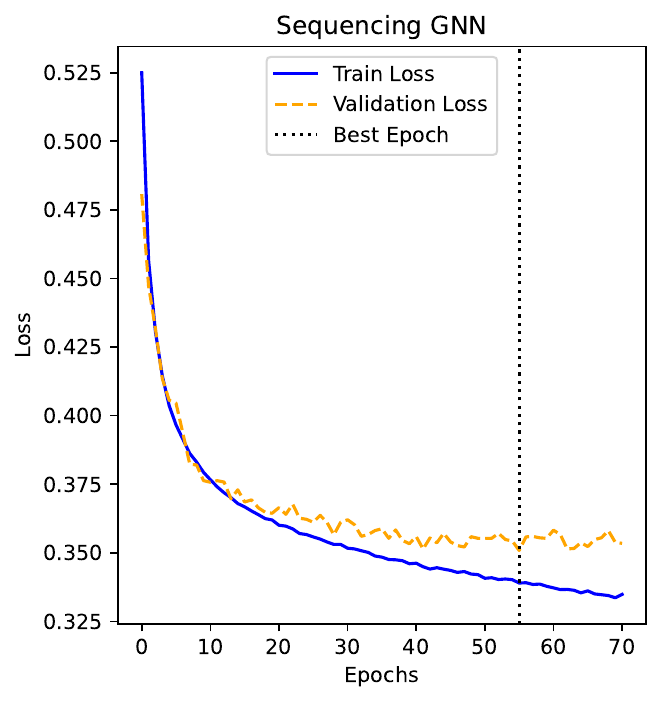}} \subfloat[]{%
    \includegraphics[width = 0.35\textwidth]{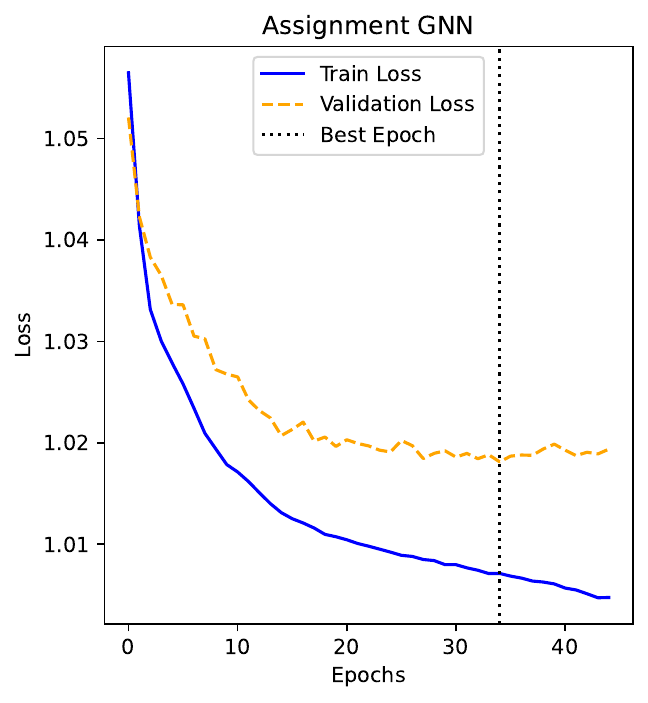}}%
  \caption{Training and validation loss curves for (a) sequencing and (b) assignment GNNs on the Mixed dataset. Models are trained for a maximum of 100 epochs.} 
  \label{fig:gnn_losses}

\end{figure}

    Table \ref{tab:gnn_training_stats} summarizes the relevant training statistics for both GNNs across 7,000 batches. We can see that HeatFlow can be retrained in a reasonable amount of time in the event of a substantial change in the distribution of workflows in the cluster. Figure \ref{fig:gnn_losses} presents the training and validation loss trajectories for the sequencing and assignment models trained on the Mixed dataset. Both models exhibit rapid loss reduction during the initial training epochs, followed by stable convergence. Although the training losses continue to decrease gradually, the validation losses remain approximately constant, indicating mild overfitting during later epochs. Consequently, the model checkpoint corresponding to the minimum validation loss is retained for evaluation.
    
\begin{table}[!htbp]
    \linespread{1}\selectfont
  \centering    
  \small
  \renewcommand{\arraystretch}{1.15}
  \setlength{\tabcolsep}{5pt}

  \begin{tabular}{c c c c}
    \toprule
    \textbf{Type}
    & \makecell{\textbf{Number of}\\\textbf{Training}\\\textbf{Batches}}
    & \makecell{\textbf{Wall-Clock}\\\textbf{Time (min)}}
    & \makecell{\textbf{Epoch}\\ \textbf{Time (s)}}\\
    \midrule

    Sequencing
    & 7000
    & 20.2
    & $17.07 \pm 0.21$ \\

    Assignment
    & 7000
    & 4.05
    & $9.38 \pm 0.03$ \\

    \bottomrule
  \end{tabular}
\caption{HeatFlow's Training Statistics for the Mixed Dataset}
\label{tab:gnn_training_stats}
\end{table}

\section{Evaluation}\label{results}

We evaluate the performance of HeatFlow using the datasets described in Section \ref{data} along the following dimensions:

\begin{enumerate}
  \item Adaptability: Is our architecture flexible enough to learn scheduling policies from the MILP for different datasets? We evaluate this by training HeatFlow on each dataset and evaluate it on the same dataset.
  
  \item Generalizability: Can HeatFlow perform well when it is trained on one dataset and evaluated on another? We perform a series of pairwise train-test comparisons between the datasets and measure the percentage difference in the gap compared to all the heuristic baselines.   
  
  \item Cluster Load: Does HeatFlow perform well in a busy cluster? We verify this by plotting the difference in job completion times compared to the best heuristic baseline over different cluster loads---ratio of the number of operations to the number of executors.
  
  \item Ablation Study: We try to answer the following questions: (i) How much do the sequencing and partitioning GNNs contribute to the overall performance of HeatFlow? We test this by isolating the performance of each GNN and compare it with baselines. (ii) What is the tradeoff between the step size and solve time in the HeatFlow Heuristic? This is tested by measuring the gap and solve time over different step sizes.
  
  \item Computational Efficiency: What is the trade-off  between solution quality and schedule-generation latency with decoder step size? How does HeatFlow's end-to-end scheduling latency compare with the baselines?
  
  \item Robustness: Can HeatFlow perform well in a cluster with uncertainties in processing times? We have tested this by connecting it to a Kubernetes cluster that simulates pod lifecycle events and comparing job completion times with heuristic baselines.  

\end{enumerate}

\begin{figure}[!htbp]
  \centering
  \subfloat[TPCH]{%
    \includegraphics[width = 0.45\textwidth]{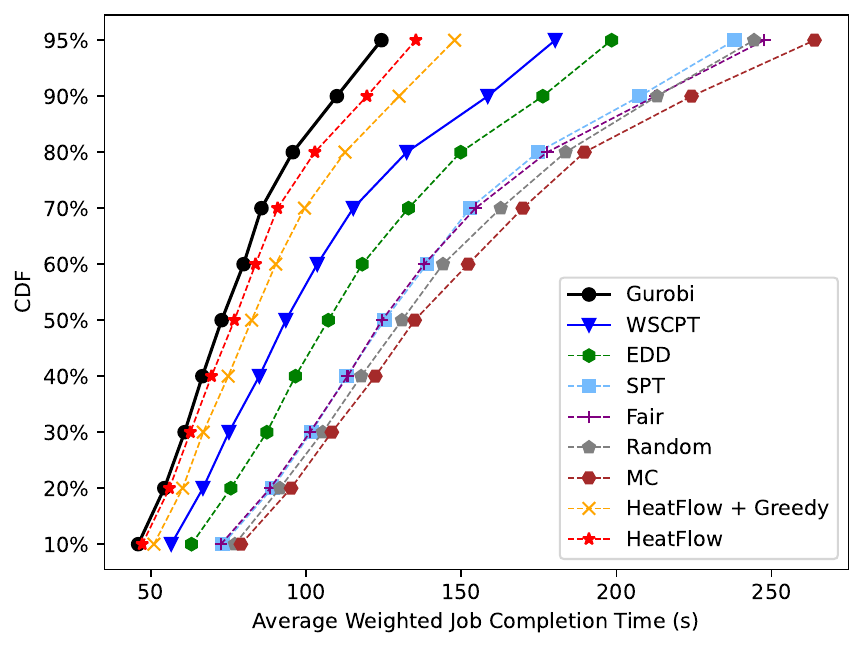}}%
  \quad
  \subfloat[Alibaba]{%
    \includegraphics[width = 0.45\textwidth]{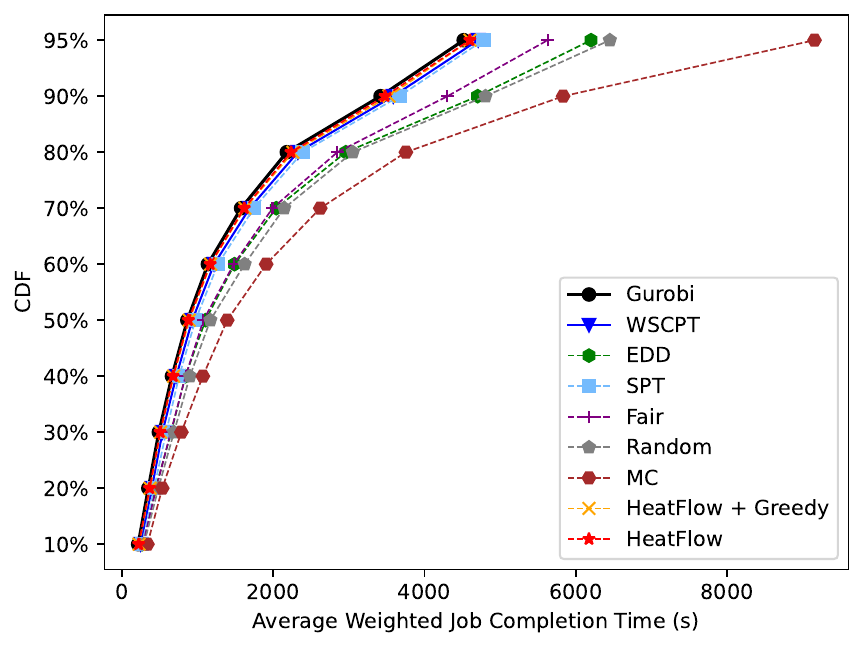}}%
  
  \subfloat[SRASearch] {%
    \includegraphics[width = 0.45\textwidth]{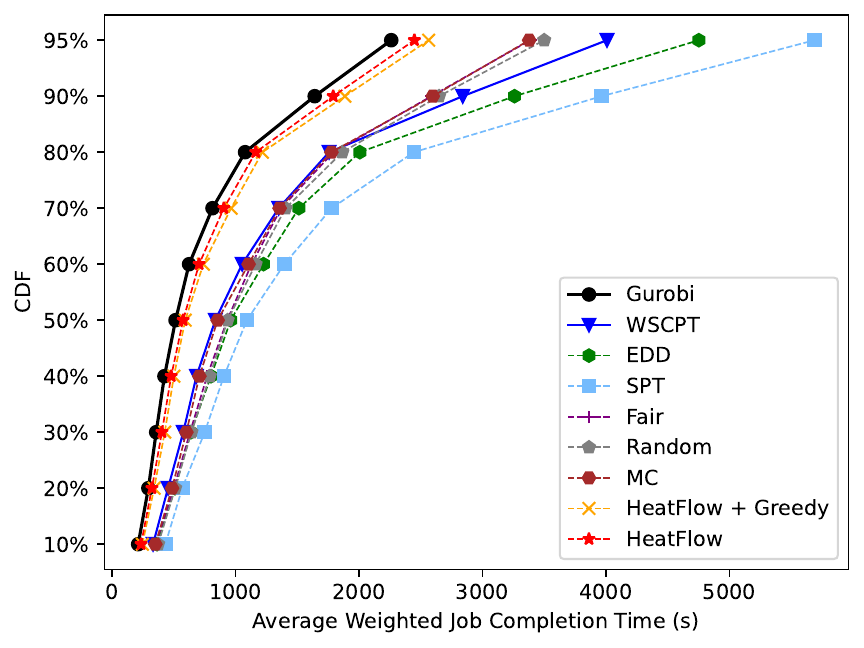}\label{sra}}%
  \quad
  \subfloat[Mixed] {%
    \includegraphics[width = 0.45\textwidth]{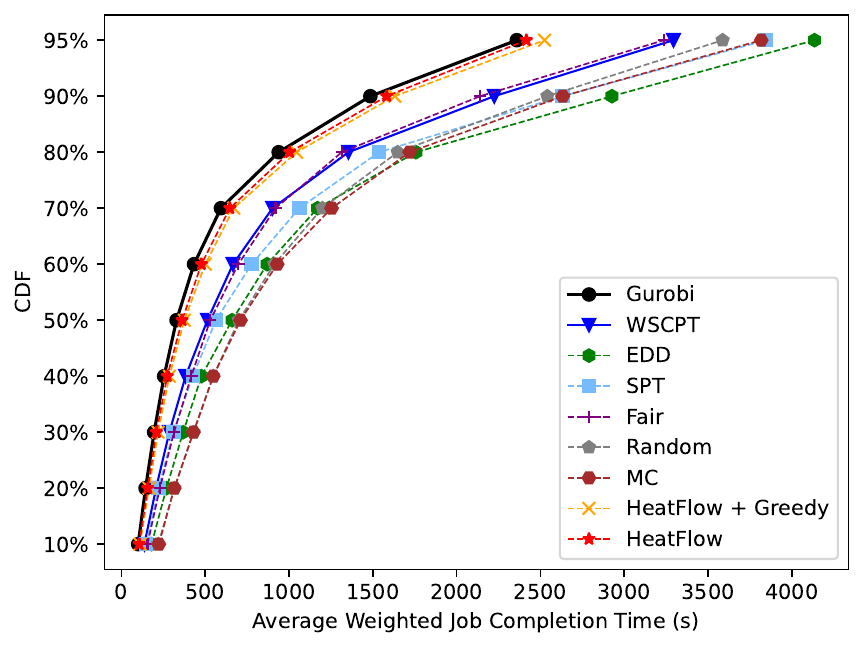}\label{mixed}}%

  \caption{Cumulative distribution plots comparing the average weighted job completion time of HeatFlow with the baselines on all datasets.} 
  \label{fig:jct_comparison}

\end{figure}
  



  


\subsection{Adaptability}\label{adapt}

\begin{table}[!htbp]
  \centering    
  \setlength{\tabcolsep}{3pt} 
  \resizebox{0.9\linewidth}{!}{%
  \begin{tabular}{l c c c c c c c c}
      
    \hline
    \multirow{2}{*}{\textbf{Method}} & \multicolumn{2}{c}{\textbf{TPCH}} & \multicolumn{2}{c}{\textbf{Alibaba}} & \multicolumn{2}{c}{\textbf{SRASearch}} & \multicolumn{2}{c}{\textbf{Mixed}} \\
    
    \cline{2-3} \cline{4-5} \cline{6-7} \cline{8-9}
    
    & \textbf{Gap} & \textbf{WC} & \textbf{Gap} & \textbf{WC} & \textbf{Gap} & \textbf{WC} & \textbf{Gap} & \textbf{WC} \\
    \hline
    
    \textbf{HeatFlow ($h = 0.04$)} & \textbf{5.44 $\pm$ 7.54} & \textbf{1351} & \textbf{2.91 $\pm$ 4.48} & \textbf{1054} & \textbf{10.80 $\pm$ 14.80} & \textbf{1069} & \textbf{8.08 $\pm$ 9.89} & \textbf{1279} \\
    HeatFlow + Greedy & 14.26 $\pm$ 12.13 & 148 & 4.12 $\pm$ 6.23 & 497 & 16.65 $\pm$ 17.49 & 121 & 12.70 $\pm$ 12.87 & 264 \\
    WSCPT             & 32.12 $\pm$ 22.96 & 79 & 8.60 $\pm$ 7.62 & 63 & 64.05 $\pm$ 23.34 & 11 & 47.93 $\pm$ 27.92 & 15 \\
    EDD               & 51.25 $\pm$ 35.79 & 18 & 40.24 $\pm$ 69.17 & 9 & 91.48 $\pm$ 56.86 & 4 & 105.64 $\pm$ 10.24 & 4 \\
    SPT               & 76.90 $\pm$ 42.35 & 5 & 16.03 $\pm$ 15.33 & 2 & 119.90 $\pm$ 52.48 & 0 & 68.78 $\pm$ 48.07 & 0 \\
    Fair              & 78.33 $\pm$ 42.99 & 0 & 35.68 $\pm$ 56.71 & 1 & 72.49 $\pm$ 35.21 & 1 & 59.62 $\pm$ 45.24 & 11 \\
    Random            & 84.97 $\pm$ 44.03 & 0 & 50.64 $\pm$ 77.40 & 0 & 77.81 $\pm$ 38.32 & 2 & 116.31 $\pm$ 95.63 & 1 \\
    MC                & 92.92 $\pm$ 49.88 & 1 & 95.36 $\pm$ 143.39 & 0 & 66.63 $\pm$ 35.27 & 1 & 121.81 $\pm$ 101.72 & 1 \\
    \hline
  \end{tabular}%
  }
\caption{Comparing Gaps (Mean $\pm$ SD\%) \& Win Counts (WC)}
\label{tab:adapt_results}  
\end{table}

As mentioned in Section \ref{gnn}, HeatFlow tries to capture inherent patterns in the MILP solutions to the WSP. On the other hand, workflows in the real-world can vary significantly in terms of their size and structure, which can lead to different scheduling policies for different datasets. In the event of a significant change in the type of workflows observed in the system, HeatFlow can be re-trained on new data to adapt to new scheduling policies. In order to test its adaptability, we train separate models for each of the datasets mentioned in Section \ref{data} and evaluate it on the dataset it is trained on. Figure \ref{fig:jct_comparison} shows that the average weighted job completion times while using HeatFlow is closer to the MILP solutions than all the baselines. Table \ref{tab:adapt_results} shows the mean and standard deviation of the gaps for 1500 instances in the test dataset. Win Counts (WC) for a particular method indicates the number of batches for which it returns schedules with average weighted job completion times that are less than or equal to the minimum observed across all other baselines. Note that for a given instance, it is possible for two or more methods to have the same average job completion time that is also the minimum across all the tested methods. The results show that HeatFlow has the smallest gap and the highest win counts---indicating its ability to adapt to different datasets.

\subsection{Generalizability}\label{generalize}

\begin{figure}[!htbp]
  \centering
  \includegraphics[width = 0.45\textwidth]{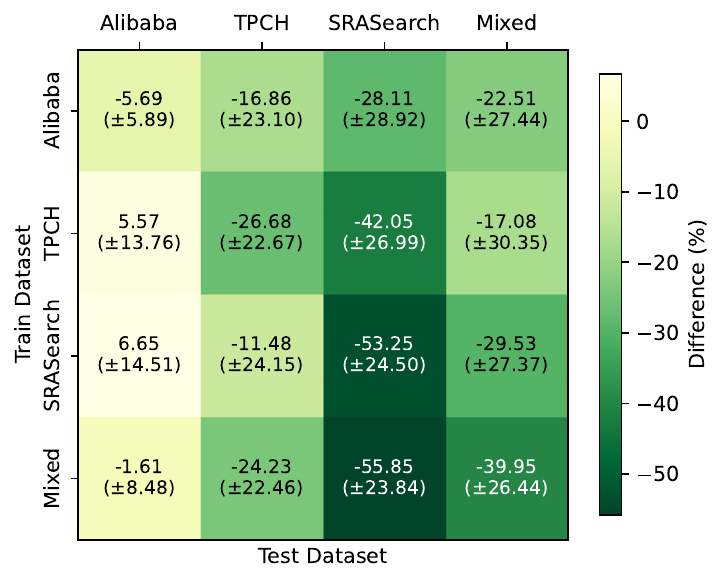}
  \caption{Percentage differences in the total weighted completion time compared to the best heuristic baseline when HeatFlow is trained on one dataset and evaluated on another. Values are reported as the mean ($\pm$ one standard deviation) across test instances. Negative mean values indicate that HeatFlow achieves a lower total weighted completion time than WSCPT, whereas positive values indicate that the baseline performs better.}
  \label{fig:generalize}
\end{figure}

Given that workflow scheduling is shown to be \textit{NP-hard}~\cite{ullman_np-complete_1975} it is unlikely that HeatFlow can learn near-optimal scheduling policies for any input. In order to test the extent to which it can learn from MILP solutions, we perform a series of pairwise train-test comparisons between the datasets. In other words, we train HeatFlow on one dataset and evaluate on all other datasets to measure the percentage difference in the total weighted completion time compared to the best heuristic baseline. From Fig.~\ref{fig:generalize}, we see that HeatFlow generally performs the best when trained and evaluated on the same dataset, but is still able to perform substantially better than the heuristics for Mixed-SRASearch, Mixed-TPCH, Alibaba-Mixed, Alibaba-TPCH, and most of the other cases. This shows that it is capable of extrapolating its learned scheduling policies to different unseen datasets.

\subsection{Cluster Load}\label{cload}

\begin{figure}[!htbp] 
  \centering
  \subfloat[Low Load (5-25)]{%
    \includegraphics[width = 0.48\linewidth]{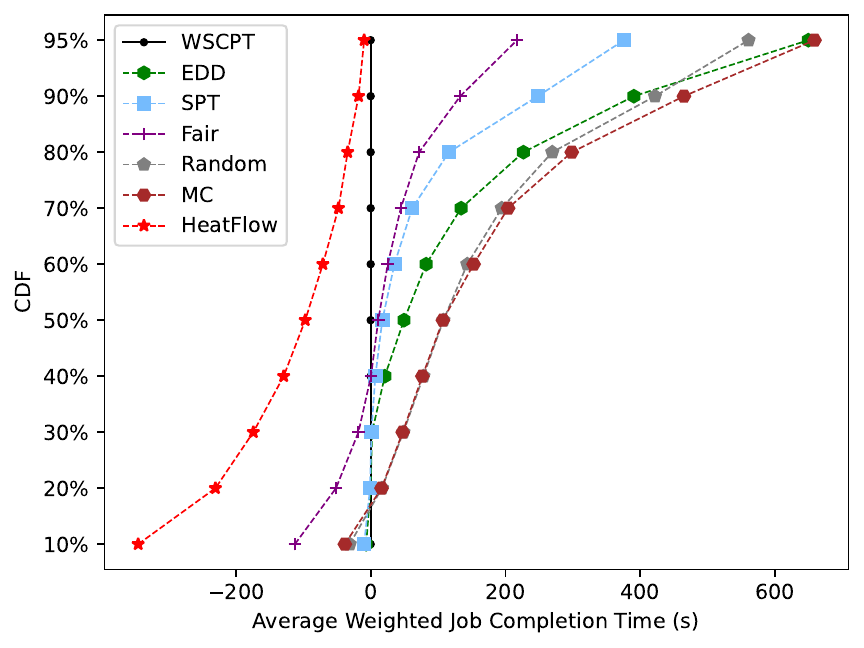}}%
  \subfloat[High Load (25-50)]{%
    \includegraphics[width = 0.48\linewidth]{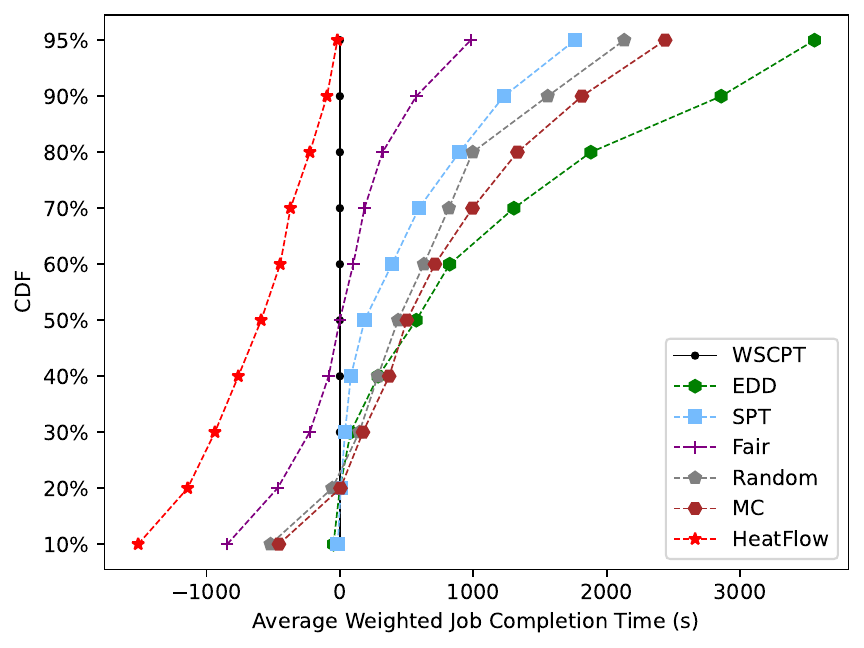}}%

  \caption{Average job-completion time relative to the WSCPT baseline for the mixed-workload dataset under two operating regimes: low load (lightly–populated queue) and high load (heavily–populated queue). Note that there do exist some inputs where Fair, Random and MC perform better than WSCPT, but still fall short of HeatFlow.} 
  \label{fig:load_comparison}
\end{figure}

The ideal scheduler should have the ability to perform well in a wide range of cluster environments. As seen from the previous results, HeatFlow is able to learn better scheduling policies for batches containing workflows with different topologies and specifications. In particular, it should also be able to efficiently manage all of its executors regardless of cluster load---defined as the ratio of the total number of operations in the batch to the total number of available executors. In order to test this, we create two scenarios with different cluster loads for the mixed dataset: (i) low load, where the ratio can be in the range of 5-25, and (ii) high load, where the ratio can be in the range of 25-50. Performance under high cluster load is especially critical, as longer job queues amplify the benefits of improved scheduling policies, significantly enhancing resource utilization~\cite{cluster_queue}. We then evaluate the difference in the average job completion times compared to the heuristic baseline with the best average performance (WSCPT) from Table \ref{tab:adapt_results}. We can see from Fig.~\ref{fig:load_comparison} that HeatFlow is able to outperform the best heuristic baseline substantially during high and low cluster loads. During high cluster loads, HeatFlow has a bigger difference in average weighted job completion times, indicating that it is able to efficiently manage resources.
\subsection{Ablation Study}\label{ablation}
In order to independently test the effectiveness of the sequencing and partitioning GNNs and help us provide insights into the quality of their individual decisions, we have tested the impact of including each one of them. In particular, we have tested HeatFlow with greedy assignments to help us answer the following questions:
\begin{enumerate}
  \item How do HeatFlow's sequencing decisions compare to the other baselines?
  \item How do HeatFlow's partitioning decisions compare to using the greedy heuristic?
\end{enumerate}
We attempt to answer the first question by running HeatFlow with its assignments replaced by greedy assignments (denoted by HeatFlow + Greedy) and compare them to all baselines that use greedy assignments. Since the greedy heuristic assigns operations to executors based on executor wall-clock times, a better sequencing policy would lead to smaller job completion times. We can see from Fig.~\ref{fig:jct_comparison} and Table~\ref{tab:adapt_results} that HeatFlow + Greedy yields smaller job completion times than any of the other heuristic baselines that also use the greedy heuristic, implying that it is able to learn better sequencing policies. In particular, it is able to outperform the best heuristic baseline (WSCPT) on average by 17.86\% on TPCH, 4.48\% on Alibaba, 47.4\% on SRASearch and 35.23\% on the Mixed dataset.

In order to assess HeatFlow’s partitioning decisions, we compare its performance with HeatFlow + Greedy; the only difference between the two would be the manner in which partitioning decisions are made---highlighting the impact of predicting partitions. HeatFlow’s advantage is most pronounced on the TPCH and SRASearch workloads, where it performs better than HeatFlow + Greedy by 8.82\% and 5.85\%, respectively; the improvement is more modest on the Alibaba (1.21\%) and Mixed (4.62\%) datasets. This indicates that predicting partitions adds value to the overall scheduling policy by learning better partitioning policies than a greedy heuristic. 
\subsection{Computational Efficiency}\label{comp_eff}
\begin{figure}[!htbp]
  \centering
  \includegraphics[width = 0.44\linewidth]{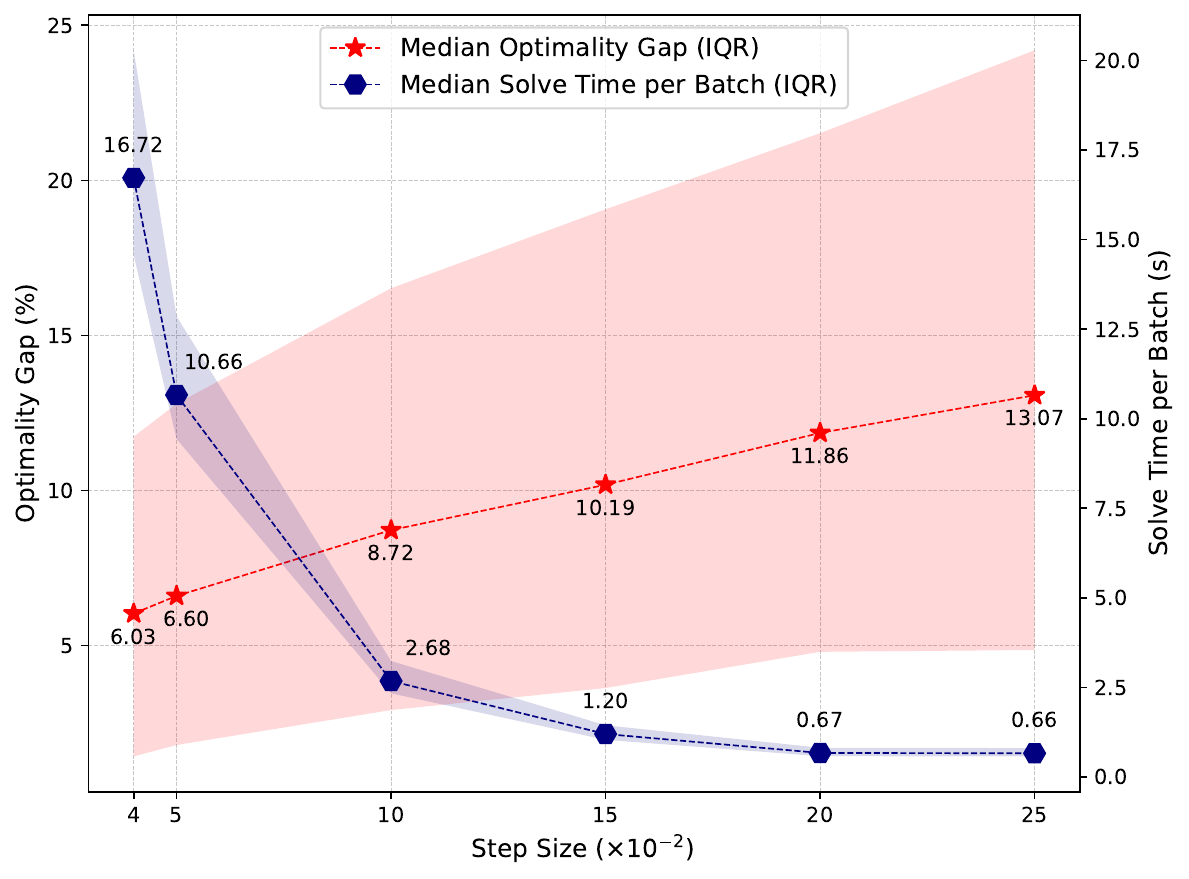}
  \caption{HeatFlow's trade-off between scheduling latency and solution quality with the mixed dataset across different step sizes.}
  \label{fig:time_opt}
\end{figure} 
Figure \ref{fig:time_opt} illustrates the effect of the threshold step size on HeatFlow’s performance in terms of the median gap and median solve time per batch; the shaded regions represent the corresponding interquartile ranges (IQRs). As the step size increases, the heuristic evaluates fewer threshold combinations, reducing runtime at the cost of larger gaps and greater variability in solution quality. Conversely, smaller step sizes explore the search space more thoroughly, producing higher-quality solutions with lower variability but requiring longer solve times. HeatFlow ($h = 0.2$) when tested on the mixed dataset takes 0.646 $\pm$ 0.136 s/batch for small batches containing 50--75 operations and 0.911 $\pm$0.152 s/batch for large batches containing 75--100 operations.

\subsection{Robustness}\label{robustness}
Evaluating scheduling algorithms solely using offline simulations or theoretical models often neglects some uncertainties such as pod lifecycle events, node variability, and runtime jitters. We conduct experiments using KWOK, an open-source and lightweight, yet powerful Kubernetes cluster simulator that runs on a laptop-sized footprint~\cite{kwok}. KWOK helps us in systematically studying and quantifying the performance of HeatFlow when subjected to operational variability representative of real-world scenarios. Instead of running a real kubelet or container runtime, KWOK’s controller writes pod and node status directly into the API-server, emulating lifecycle events so that any standard client behaves as if it were interacting with a full cluster. It includes functionalities such as creating or deleting multiple clusters, creating and scaling fake nodes, creating custom “Stage” definitions that simulate real node and pod lifecycles, and many more. Since KWOK does not start containers or consume real CPU/RAM resources, it is ideal for controller development, scalability testing, scheduler performance testing, and other use cases.
\begin{figure}[!htbp]
  \centering
  \includegraphics[width = 0.5\textwidth]{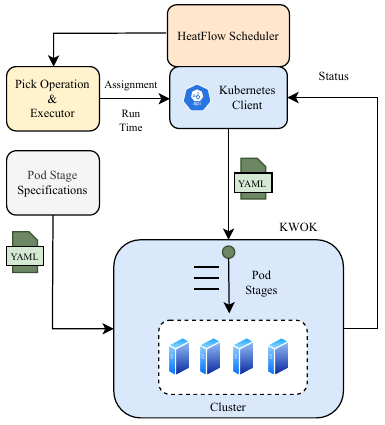}
  \caption{HeatFlow selects a ready operation and its executor. The Kubernetes client submits a YAML pod specification to KWOK, which simulates the pod's lifecycle on that executor. The client tracks pod status to measure the operation's completion time.}
  \label{fig:kwok_imp}
\end{figure}
\begin{figure}[!htbp]
  \centering
  \subfloat[Default KWOK Jitter (up to 4s/stage)]{%
    \includegraphics[width = 0.45\textwidth]{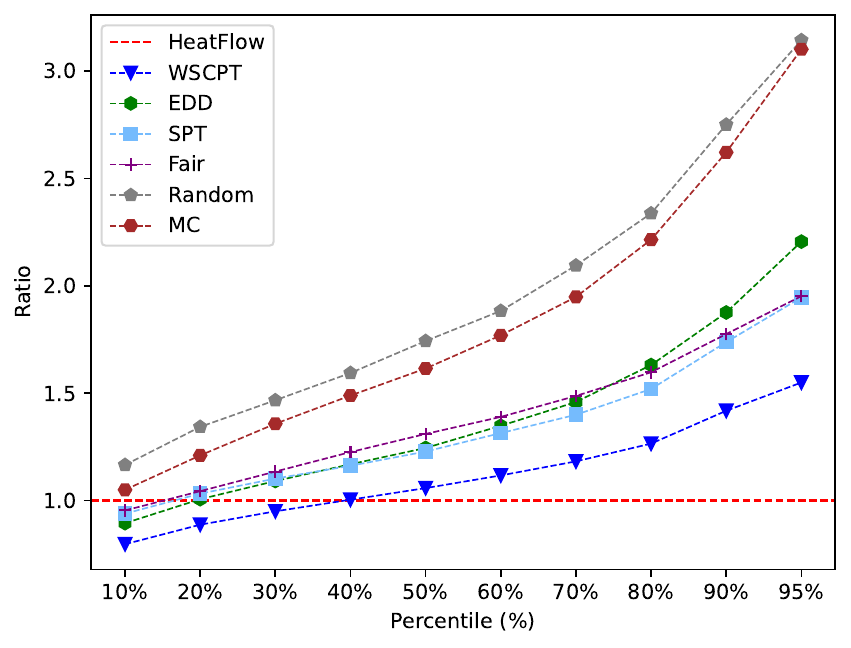}}%
  \quad
  \subfloat[$2\times$ KWOK Jitter (up to 8s/stage)]{%
    \includegraphics[width = 0.45\columnwidth]{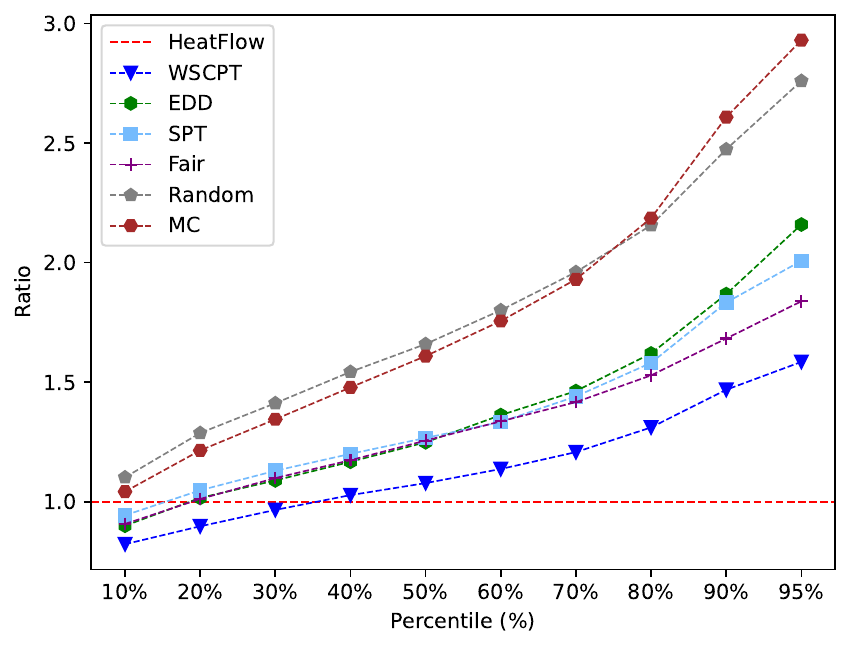}}%

  \caption{Relative performance of baseline schedulers compared with HeatFlow on the mixed test set after injecting realistic pod-lifecycle delays with KWOK.} 
  \label{fig:kwok_results}
\end{figure}

We demonstrate the impact of runtime uncertainties on the schedule generated by HeatFlow by adding some uniformly distributed delays on all stages of the pod life-cycle events and observed that HeatFlow is more robust compared to all the heuristic baselines. Figure \ref{fig:kwok_imp} depicts our setup---every operation is assumed to be a single pod, consisting of a single container that needs to run in order to complete the operation. Pod lifecycle events are defined in the KWOK documentation~\cite{kwok}, and include the following: (i) pod creation, (ii) starting the init container, (iii) init container completion, (iv) starting the main container, (v) main container completion, (vi) pod deletion. Events are simulated by creating a custom stage definition YAML file for each stage. We use the default duration of 1s for each stage (except the main container completion stage) for all tests, but vary the jitter durations from up to 4s/stage to up to 8s/stage to simulate the realities of a cluster in practice. A jitter value of 4s/stage implies that KWOK uniformly samples a delay duration in the range [0,4] and adds that to the default duration of 1s for that stage. The main container runtime is set to the duration of the operation from the DAG, thereby ensuring that the pod runs for at least the specified duration of the operation. Jitter also helps in testing the robustness of the scheduling policies learned by HeatFlow in the presence of uncertainties in operation runtimes. Note that the median and mean operation durations for the mixed dataset are 1.01s and 8.56s, implying that the inclusion of jitters can significantly alter weighted completion times as compared to a scenario without KWOK. Kubernetes continually monitors the status of the pod, using which we measure the actual time it takes to execute an operation on the cluster. Figure \ref{fig:kwok_results} demonstrates that HeatFlow performs better than all heuristic baselines under default and $2\times$ jitter conditions for about 60-65\% of test samples with the mixed dataset. HeatFlow has a 8.87\% and 11.38\% improvement in average job completion times for the default and $2\times$ jitter scenarios respectively compared to WSCPT, implying that HeatFlow is less affected by uncertainties in processing times.
\subsection{Comparison with an ML/RL Method}
Although existing neural schedulers have modeled constraints similar to HeatFlow, none have considered the exact combination of weighted workflows, parent-child moving costs, ready-times \& soft-deadlines with tardiness penalties, and indivisible operations. We have therefore chosen a similar RL-based scheduler~\cite{mao_learning_2019}, modified it, and denoted the result as Decima++. We use the more recent implementation~\cite{sparkschedsim}, since the original codebase~\cite{decimasim} is outdated. Specifically, we modify HeatFlow such that (i) parent-child moving costs are zero, (ii) tardiness penalties are zero, and (iii) workflow weights are all set to 1 to make its objective the unweighted job completion time. On the other hand, we modify~\cite{sparkschedsim} by (i) restricting every stage to only have a single indivisible task, and (ii) removing the simulator's executor warm-up and job-switching overheads, so that every operation runs for exactly $T_o$. Each batch forms a single episode in which workflows are released at their ready times $R_i$, and Decima++ takes actions greedily in accordance with its trained policy.

On TPCH batches, HeatFlow ($h = 0.2$) trained on TPCH attains job completion times that are on average $8.02 \pm 12.5\%$ lower than the pre-trained TPCH checkpoint in~\cite{sparkschedsim}, at a scheduling latency of $0.81 \pm 0.12$ s/batch against Decima++'s $0.81 \pm 2.15$ s/batch. The mean scheduling latencies are similar, but Decima++'s variance is larger, since its sequential policy queries the network once per scheduling decision and its latency therefore grows with the number of operations in the batch. Reducing the step size $h$ to 0.15 improves the quality margin to $9.37 \pm 12.1\%$, but at a higher latency of $1.37 \pm 0.19$ s/batch, consistent with the tradeoff from Fig.~\ref{fig:time_opt}.

\section{Conclusion} \label{conclusion}
We introduced \textit{HeatFlow}, a non-autoregressive GNN-based approach for solving the cloud workflow scheduling problem. Our methodology addresses the inherent trade-off between the speed of heuristic schedulers and the optimality provided by MILP solutions. HeatFlow leverages GNN predictions to determine operation sequencing and resource allocation, effectively utilizing structural insights from high-quality MILP solutions while maintaining inference efficiency.

Empirical evaluations of HeatFlow across TPCH, Alibaba, and SRA workflows demonstrate its ability to adapt to different datasets and extrapolate its learned policies to different unseen datasets. HeatFlow generally performs the best when trained and tested on the same dataset---achieving mean gaps of 2.91\% on the Alibaba dataset, 5.44\% on the TPCH dataset, and around a 53\% improvement over the best heuristic baseline for the SRASearch dataset. Ablation studies illustrate the contributions of the sequencing and partitioning GNN components, emphasizing the value of learning-based decision making. Experiments testing HeatFlow's computational efficiency highlight the tradeoff between high solve time and low gaps. 
 Finally, experiments conducted on a simulated Kubernetes KWOK cluster further validate HeatFlow's robustness where it outperforms heuristic baselines on average by 8.87\% and 11.38\% for the default and $2\times$ jitter scenarios, respectively.

Despite these advancements, HeatFlow's effectiveness relies on the availability and quality of MILP-generated training data, which may present challenges for extremely large-scale or rapidly changing workloads. Moreover, changes in workflow topology can create a distribution shift between training and deployment. Under such conditions, the learned sequencing and partitioning decisions may be less reliable. Although HeatFlow empirically beats all of our tested baselines, it does not guarantee optimality or a bound on the quality of the solutions it returns. Furthermore, the current approach assumes homogeneous executor resources, deterministic operation durations and batched workflow arrivals. These assumptions do not fully represent clusters containing heterogeneous resources, multithreaded execution, operation preemption, or operations that can be split and worked on by multiple executors simultaneously. In addition, because HeatFlow predicts relationships between pairs of operations, the number of candidate predictions can grow quadratically with the batch size. Although the inference time remains efficient at the workload sizes evaluated in this study, further studies would need to be conducted to study latency in massively large cloud computing environments.

Future work can be directed towards an adaptive or online version of HeatFlow that monitors workload distribution drift, periodically relabels recent or difficult instances using the MILP formulation, and fine-tunes the GNNs using a mixture of historical and newly observed workloads. Since HeatFlow is known to perform well when trained on one dataset and tested on another, it is expected to generalize well in the presence of distribution shifts. In the online setting, HeatFlow can be used to make batched decisions across periodic instances in time. Incomplete jobs can be pooled with the newly arrived workflows and a new set of decisions can be made. Another line of work can be directed towards trying a different representation of the input instances and using diffusion models that have been shown to perform better than all other non-autoregressive approaches for selected combinatorial optimization problems. In addition, future studies can explore including some additional real-world uncertainties such as executor failures, network congestion, preemptive scheduling, operation splitting, and heterogeneous executor resources.


\section*{Declaration of Generative AI and AI-Assisted Technologies in the Writing Process}
\aidisclosure{}

\section*{Acknowledgments}

This research was supported and funded by IBM-Illinois Discovery Accelerator Institute (IIDAI). We thank our colleagues Jungeun Shin from the University of Illinois Urbana Champaign and Chen Wang from IBM Research for inspiring discussions and opinions during the development of this research. Additionally, this research used the Delta advanced computing and data resource which is supported by the National Science Foundation (award OAC 2005572) and the State of Illinois. Delta is a joint effort of the University of Illinois Urbana-Champaign and its National Center for Supercomputing Applications.


\bibliographystyle{elsarticle-num}
\bibliography{omega-heatflow-ref}

\end{document}